\pdfoutput=1
\documentclass[11pt,a4paper]{article}
\usepackage[margin=25mm]{geometry}
\usepackage[T1]{fontenc}
\usepackage{lmodern,amsmath,amssymb,graphicx,booktabs,siunitx,xcolor,tikz,array}
\newcommand{\Cdl}{C_\mathrm{dl}}
\usepackage{placeins}
\usetikzlibrary{arrows.meta,positioning,fit}
\usepackage[numbers,sort&compress]{natbib}
\usepackage{setspace}
\usepackage[hidelinks]{hyperref}
\graphicspath{{figures/}}

\begin{document}

\begin{titlepage}
\begin{center}
{\Large\bfseries Advanced BMS with soft short-circuit detection using a sensorless multi-timescale thermal DFN model and a GRU detector\par}
\vspace{8mm}
Remus Teodorescu\textsuperscript{a,*},
Nicolai A. Weinreich\textsuperscript{a},
Muhittin Berke Bilgin\textsuperscript{b},
Wenzel Prochazka\textsuperscript{c},
Gergely Simon\textsuperscript{d}\par
\vspace{5mm}
{\small
\textsuperscript{a}AAU Energy, Aalborg University, Pontoppidanstræde 111, 9220 Aalborg, Denmark\\
\textsuperscript{b}Department of Artificial Intelligence Engineering, TOBB University of Economics and Technology, 06560 Ankara, T\"urkiye\\
\textsuperscript{c}NXP Semiconductors Austria GmbH \& Co KG, 8101 Gratkorn, Austria\\
\textsuperscript{d}NXP Laboratories UK Ltd, East Kilbride, Scotland, UK\\[2mm]
\textsuperscript{*}Corresponding author. E-mail: ret@energy.aau.dk\par}
\end{center}

\vspace{6mm}
\noindent\textbf{Abstract}\par
\noindent
Soft internal short circuits in lithium-ion cells drain charge slowly and produce little heat, and can stay undetected while the defect grows. In large packs of LiFePO$_4$ 4680 cells, a flat open-circuit voltage, nine cells in parallel and few temperature sensors make detection harder. This work uses only standard battery management signals: the 23 group voltages, the current and two temperature sensors of a 207-cell module. A three-dimensional multi-timescale thermal Doyle--Fuller--Newman model of the BYD FC4680 cell resolves the electrode sheet and its tabs and gives the voltage fingerprint and the hotspot of a short at any position; a module twin built on it generates training data for shorts of \SI{0.3}{\ohm} to \SI{3}{\kilo\ohm}. The detector combines a reference to the module median, a physics-based observer per group and a small two-rate gated recurrent unit. On 512 held-out two-hour scenarios it found all permanent shorts below \SI{3}{\ohm} (median delay \SIrange{1.6}{4.8}{\minute}) and 61\% at \SIrange{3}{10}{\ohm}, with 0.014 false alarms per module-hour; shorts above \SI{10}{\ohm} were missed, although some produce hotspots of tens of kelvin. On an NXP S32K5 microcontroller with a neural processing unit it takes \SI{0.48}{\milli\second} per second and found 33 of 69 shorts of \SIrange{1}{10}{\ohm} on a simulated module, none in a wrong group. With external resistors on a real cell, the response at rest was two to four times larger than in training, and equivalent group shorts of \SIrange{0.1}{11}{\ohm} at rest and \SIrange{0.3}{1.1}{\ohm} under load were all found.

\vspace{4mm}
\end{titlepage}

\section*{Nomenclature}
\addcontentsline{toc}{section}{Nomenclature}
{\small
\noindent\textbf{Abbreviations}\par\smallskip
\noindent\begin{tabular}{@{}>{\raggedright\arraybackslash}p{1.9cm}>{\raggedright\arraybackslash}p{5.4cm}>{\raggedright\arraybackslash}p{1.9cm}>{\raggedright\arraybackslash}p{5.4cm}@{}}
BMS & battery management system & NTC & negative-temperature-coefficient thermistor \\
DFN & Doyle--Fuller--Newman model & OCV & open-circuit voltage \\
TDFN & thermal DFN model & RLS & recursive least squares \\
MT-TDFN & multi-timescale TDFN model & SOC & state of charge \\
EIS & electrochemical impedance spectroscopy & RAM & random-access memory \\
FV & finite volume & LSB & least significant bit \\
GRU & gated recurrent unit & M7 & Arm Cortex-M7 core of the S32K566 \\
ISC & internal short circuit & rms & root mean square \\
LFP & LiFePO$_4$ cathode & 23s9p & 23 series groups of 9 parallel cells \\
NPU & neural processing unit & int8 & 8-bit integer arithmetic \\
\end{tabular}

\medskip
\noindent\textbf{Three-dimensional model and short circuit}\par\smallskip
\noindent\begin{tabular}{@{}>{\raggedright\arraybackslash}p{1.9cm}>{\raggedright\arraybackslash}p{5.4cm}>{\raggedright\arraybackslash}p{1.9cm}>{\raggedright\arraybackslash}p{5.4cm}@{}}
$s$, $z$ & position along the electrode, height (m) & $r$, $\theta$ & radius (m), angle (rad) of the cell \\
$L_e$ & electrode length, \SI{5.37}{\metre} & $p$, $r_0$ & winding pitch, inner radius of the roll (m) \\
$\phi_{\mathrm{Al}}$, $\phi_{\mathrm{Cu}}$ & foil potentials (V) & $\sigma\delta$ & foil sheet conductance (S) \\
$R_{\square}$ & foil sheet resistance ($\Omega$) & ASR & area-specific resistance of the stack ($\Omega\,\mathrm{m^2}$) \\
$j$ & stack current density (A\,m$^{-2}$) & $\lambda$ & current decay length along the electrode (m) \\
$U_{\mathrm{eff}}$, $r_{\mathrm{eff}}$ & column linearisation (V, $\Omega\,\mathrm{m^2}$) & $q$, $q_A$ & volumetric, areal heat (W\,m$^{-3}$, W\,m$^{-2}$) \\
$k_\perp$, $k_\parallel$ & through-stack, in-plane conductivity (W\,m$^{-1}$K$^{-1}$) & $\rho c_p$ & volumetric heat capacity (J\,m$^{-3}$K$^{-1}$) \\
$h$ & heat-transfer coefficient (W\,m$^{-2}$K$^{-1}$) & $T$ & temperature (K) \\
$R_{\mathrm{sc}}$ & short resistance ($\Omega$) & $I_{\mathrm{sc}}$, $P_{\mathrm{sc}}$ & short current (A), power (W) \\
$w$ & footprint of the short (m) & $U$, $V$, $i$ & OCV, terminal voltage (V), current (A) \\
$Z_{\mathrm{cell}}$ & cell impedance ($\Omega$) & $Z_{\mathrm{th}}$, $Z_{\mathrm{tr}}$ & impedance seen by the short, transfer impedance ($\Omega$) \\
A, B & foil cases: teardown, calibrated & P1--P7 & positions of the heater test, not yet run (Fig.~\ref{fig:exploded}d) \\
\end{tabular}

\medskip
\noindent\textbf{MT-TDFN column (Table~\ref{tab:mtdfn})}\par\smallskip
\noindent\begin{tabular}{@{}>{\raggedright\arraybackslash}p{1.9cm}>{\raggedright\arraybackslash}p{5.4cm}>{\raggedright\arraybackslash}p{1.9cm}>{\raggedright\arraybackslash}p{5.4cm}@{}}
$x$ & through-thickness coordinate (m) & $c_e$, $\phi_e$ & electrolyte concentration (mol\,m$^{-3}$), potential (V) \\
$\phi_s$ & solid potential (V) & $\bar c_s$, $c_{se}$, $\bar q$ & mean, surface concentration, flux moment of a particle \\
$j^{Li}$, $j_{\mathrm{dl}}$ & reaction, double-layer current (A\,m$^{-3}$) & $C_{\mathrm{dl}}$ & double-layer capacitance (F\,m$^{-2}$) \\
$v_f$, $R_f$, $C_f$ & cathode film voltage, resistance, capacitance & $\eta$, $i_0$ & overpotential (V), exchange current density \\
$\vartheta$, $\bar\vartheta$ & surface, mean stoichiometry of the cathode & $m_k$, $\tau_k$ & branch populations, their time constants \\
$\eta_{\mathrm{sh}}$, $e_j$, $Z$ & shell overpotential, its states, shell memory & $\varepsilon$, $a_s$, $r_s$ & volume fraction, specific area, particle radius \\
\end{tabular}

\medskip
\noindent\textbf{Detector}\par\smallskip
\noindent\begin{tabular}{@{}>{\raggedright\arraybackslash}p{1.9cm}>{\raggedright\arraybackslash}p{5.4cm}>{\raggedright\arraybackslash}p{1.9cm}>{\raggedright\arraybackslash}p{5.4cm}@{}}
$\Delta v_g$ & deviation of group $g$ from the module mean (V) & $r_g$, $c_g$, $e_g$ & resistance deviation, offset, residual \\
$I_c$ & module C-rate & $N_p$, $Q$ & cells in parallel, cell capacity (A\,h) \\
$\Delta V$, $\Delta V_0$ & drift, onset step of a group voltage (V) & $p$ & short probability (network output) \\
\end{tabular}
\par}
\clearpage

\section{Introduction}
\label{sec:intro}

An internal short circuit (ISC) is a common trigger of thermal runaway in lithium-ion cells \cite{Feng2018ESM,Lai2021ESM,Zhang2021RSER}. It develops in three stages \cite{Lai2021ESM}: a soft short with extra self-discharge and little heat, then a voltage drop, then thermal runaway. Field failures are often preceded by a long first stage, in which a metal particle, a lithium dendrite or a copper deposit forms a resistive bridge through the separator \cite{Guo2016SR}. A soft short of \SIrange{1}{100}{\ohm} dissipates only \SIrange{0.1}{10}{\watt}. It may also open again (fuse) and later recur, so that the cell shows only brief transient events \cite{Zhao2025TMSC}.

Such micro shorts are hard to see from outside the cell and therefore tend to accumulate. The charge they draw is replenished by the next charge and appears only as a small imbalance. Their heat stays local: Maleki and Howard \cite{Maleki2009} showed that the location of the short decides the local temperature. A short that is not detected keeps heating the same spot of separator and can grow in area and current. Detection in the first stage is therefore the practical goal of ISC protection.

Detection methods based on BMS signals are mature for series strings with one cell per voltage channel. They compare each cell with a mean model \cite{Ouyang2015,Gao2019TIE}, track the remaining charging capacity \cite{Kong2018JPS}, filter the voltage difference \cite{Zhang2019Energy}, use correlation, entropy or kernel principal components \cite{Lai2020JES,Sun2022TTE,Schmid2022JES}, or incremental capacity \cite{Qiao2022Energy}. They resolve soft shorts from about \SI{10}{\ohm} to a few hundred ohms within one to several charge cycles. Almost all of them rely on the mapping between state of charge (SOC) and open-circuit voltage (OCV), or on aligned end-of-charge voltages. Both are weak for LFP, whose OCV is nearly flat over most of the SOC range. Wang et al.\ \cite{Wang2023JES} addressed this by timing the passage between the two LFP voltage plateaus during constant-current charging; this needs a charge through that window.

Two further features of modern large-format packs make the problem harder. First, cells are connected in parallel. In the Tesla Model Y structural pack, 828 4680 cells form 92 series groups of nine \cite{BatteryDesign2022}. A short in one cell is fed by the whole group, so its voltage signature is diluted roughly ninefold. Published solutions for parallel groups add ammeters \cite{Zhang2018SCTS,Pan2020JCP} or need at least two temperature sensors per five cells \cite{Yang2022AI}. A production module of about 200 cells has typically two NTCs. Bhaskar et al.\ \cite{Bhaskar2025AE} report the lowest detectable leakage so far, about C/4000, on field data from a series-connected locomotive pack with sufficiently exciting current. Second, the cells are large. The BYD FC4680 LFP cell has four separate aluminium cathode tabs, two connected anode tabs and one disconnected anode tab \cite{Liu2025JES}. The current path from a short to the terminals, and therefore its electrical signature, depends on where the short sits relative to these tabs. Models of 4680 cells have so far addressed normal operation and tab design \cite{Tranter2020JES,Li2021JPS,Li2023AE}, and ISC models have used small cylindrical, prismatic or pouch cells \cite{Santhanagopalan2009,Fang2014JPS,Zhao2015JES,Kim2020JES}.

Data-driven detectors have moved to field data \cite{Zhang2023NC,Cao2025NC}, and impedance-based detection works in the laboratory \cite{Kong2020JES,Cui2023JPS}. Physics-informed neural networks for batteries mostly target state of health \cite{Wang2024NC}. We found no study that trains a detector on a resolved three-dimensional model of a multi-tab cell, with the short position as a variable, and tests it on a parallel-connected module with the sensors a BMS actually has.

This paper addresses that gap for the BYD FC4680 LFP cell in a reference 23s9p module. Its contributions are:
\begin{enumerate}
\item a three-dimensional extension of the multi-timescale thermal DFN model (MT-TDFN) of our previous work \cite{Teodorescu2026MTTDFN} that resolves the electrode sheet, the discrete tabs and the end hardware of the cell (Section~\ref{sec:model});
\item a short-circuit model that gives, for any position, type and footprint, the electrical fingerprint at the terminals and the internal hotspot, condensed into a response library and a module twin that generate training data for all scenarios considered (Section~\ref{sec:short});
\item a sensorless detector that uses only the 23 group voltages and the pack current: referencing to the module median, a physics-based observer per group and one small two-rate GRU, together with an analysis of the error sources it rejects and of those it cannot (Section~\ref{sec:gru});
\item a test of the detector on held-out scenarios, with emphasis on the cases where detection fails and on the hotspots those cases leave inside the cell (Section~\ref{sec:results});
\item an implementation on an automotive microcontroller with a neural processing unit, with measured detection and cost (Section~\ref{sec:s32k5}), and tests of the electrical signature and of the detector on the measured response of a cell to external resistors, at rest and under a load profile (Section~\ref{sec:exp}).
\end{enumerate}
``Sensorless'' is used here in the sense of no sensors beyond those of a standard BMS. The term ``Physics AI NN'' is used in our group for physics-informed neural networks of this kind.

\section{Three-dimensional MT-TDFN model of the 4680 cell}
\label{sec:model}

\subsection{Cell construction and sources of non-uniformity}

\begin{figure}[p]
\centering
\includegraphics[width=0.84\textwidth]{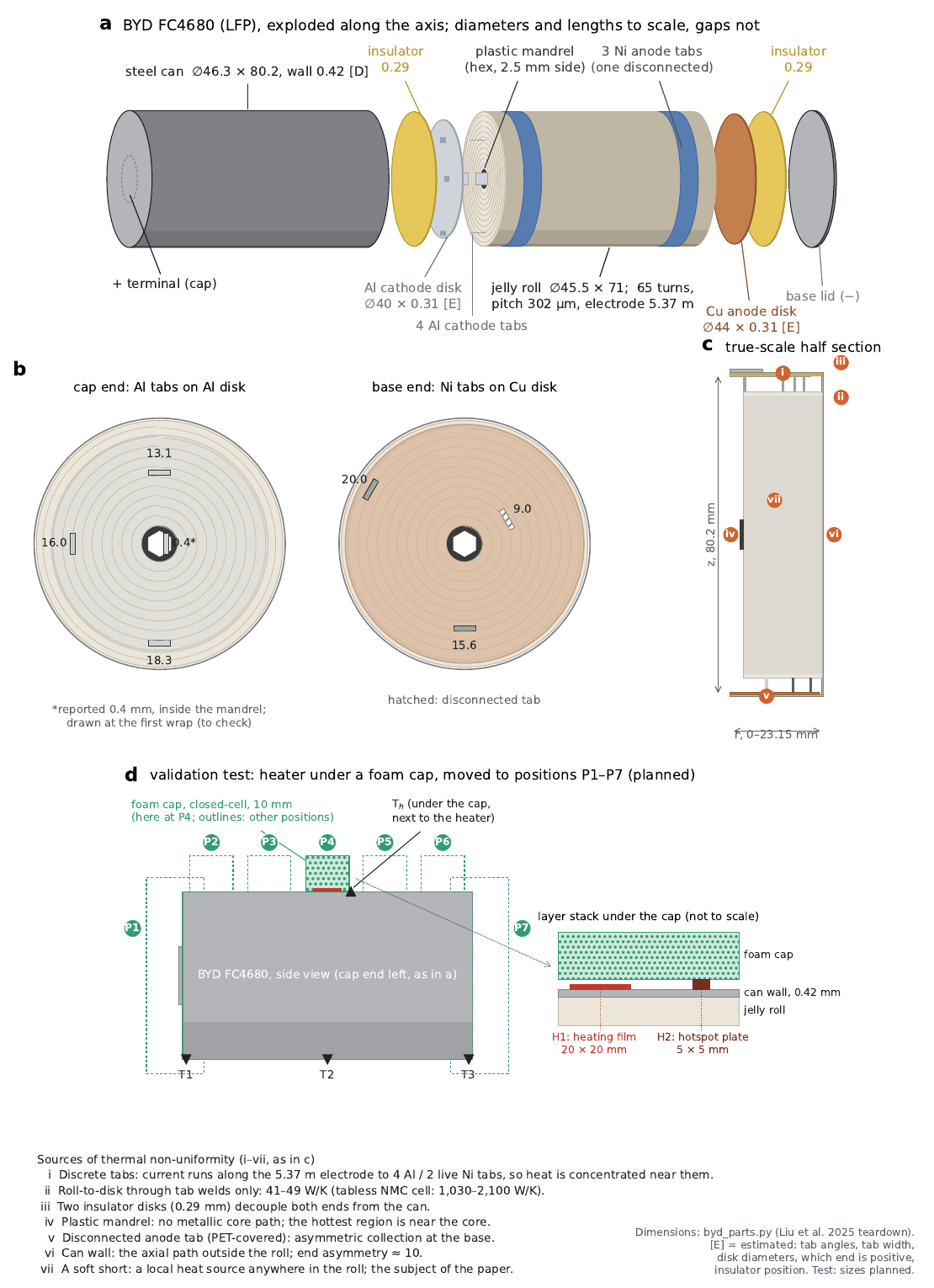}
\caption{BYD FC4680 LFP cell. (a) Exploded view along the axis; diameters and lengths to scale, gaps not. (b) Tab positions at the cap (Al cathode tabs on the Al disk) and base (Ni anode tabs on the Cu disk); hatched: disconnected tab. (c) True-scale half section with the sources of non-uniformity i--vii. (d) Thermal validation test, prepared and not yet run: a heater, either a heating film (H1, $20\times20$~\si{\milli\metre}) or a hotspot heating plate (H2, $5\times5$~\si{\milli\metre}), under a \SI{10}{\milli\metre} closed-cell foam cap, moved to positions P1 (positive end face), P2--P6 (along the can) and P7 (negative end face); drawn in place at P4, outlines at the other positions; T1--T3 the side thermocouples of \cite{Teodorescu2026P1}, T$_h$ the thermocouple next to the heater; sizes planned. Dimensions from \cite{Liu2025JES}; [E] estimated.}
\label{fig:exploded}
\end{figure}

Fig.~\ref{fig:exploded} shows the BYD FC4680 cell as modelled, exploded along its axis. Dimensions are taken from the teardown of Liu et al.\ \cite{Liu2025JES}; values marked [E] in the figure are estimated. The jelly roll (\SI{45.5}{\milli\metre} $\times$ \SI{71}{\milli\metre}) has about 65 turns at a pitch of \SI{302}{\micro\metre} on a plastic hexagonal mandrel; the electrode is \SI{5.37}{\metre} long. Four Al tabs at radii 3.4, 13.1, 15.9 and \SI{18.4}{\milli\metre}, at roughly \ang{90} intervals, connect the cathode to an Al disk; three Ni tabs connect the anode to a Cu disk, the innermost one (\SI{9.0}{\milli\metre}) PET-covered and not welded. Two insulator disks of \SI{0.29}{\milli\metre} separate the roll ends from the can.

The features numbered i--vii in Fig.~\ref{fig:exploded}c are the sources of thermal and electrical non-uniformity the model must represent: current runs along the electrode to a small number of tabs, so ohmic heat concentrates near them (i); the roll is coupled to the end disks only through the tab welds, \SIrange{41}{49}{\watt\per\kelvin} against \SIrange{1030}{2100}{\watt\per\kelvin} in a tabless cell (ii); the insulator disks decouple both ends from the can (iii); the mandrel offers no metallic core path (iv); the disconnected anode tab makes the collection at the base asymmetric (v); the can wall forms an axial path outside the roll (vi). A soft short (vii) is a local heat source anywhere in the roll. Fig.~\ref{fig:exploded}d shows the planned validation test (Section~\ref{sec:exp}): a heater under a foam cap that is moved over seven positions P1--P7, from the positive end face along the can to the negative end face.

With discrete tabs, the electrochemistry is not the same at every height and every point along the winding. Stacking two-dimensional slices along the height, as can be done for a tabless cell, is not sufficient. The model therefore resolves the electrode sheet itself, following the multi-scale multi-domain approach \cite{Kim2011MSMD,Lee2013JPS}.

\subsection{From the one-dimensional MT-TDFN to the three-dimensional cell}
\label{sec:derivation}

\paragraph{Starting point.} Table~\ref{tab:mtdfn} repeats the equations of the MT-TDFN model of \cite{Teodorescu2026MTTDFN}. It describes one repeating unit of the stack (half Cu foil, anode, separator, cathode, half Al foil; \SI{148}{\micro\metre}) along the through-thickness coordinate $x$. It assumes that every point of the electrode carries the same current and has the same temperature: the foils enter only through the terminal condition (E11), and the thermal model (E10) has two nodes, roll and can. This is adequate for a tabless cell with a uniform field and for the terminal voltage, but not for a cell with discrete tabs, where current density, state of charge and temperature vary along the electrode, and not for a short, which is a local source. The three-dimensional model keeps (E1)--(E9) unchanged and replaces (E10) and (E11) in four steps.

\begin{table}[p]
\centering\footnotesize
\caption{Equations of the MT-TDFN model, reproduced from \cite{Teodorescu2026MTTDFN}, with symbols as in the Nomenclature. $x$ runs through the repeating unit, $r$ through a particle; $\vartheta=c_{se}/c_{s,\max}$ and $\bar\vartheta=\bar c_s/c_{s,\max}$ are the surface and mean stoichiometries of the cathode, $r_\vartheta$ the rate of change of $\bar\vartheta$ (positive on discharge), averaged over the cathode in (E7) and local in (E8); $c^*$ is the surface concentration at 51\% SOC. Boundary conditions: no flux of lithium through the foils, no electrolyte current into the foils, the applied current through the aluminium foil, and continuity of all fluxes at the electrode--separator interfaces. In the three-dimensional model, (E1)--(E9) hold in every local column; (E10) and (E11) are replaced by Eqs.~(\ref{eq:sheet})--(\ref{eq:spiral}) (Section~\ref{sec:derivation}).}
\label{tab:mtdfn}
\renewcommand{\arraystretch}{1.5}
\setlength{\tabcolsep}{3pt}
\begin{tabular}{@{}p{0.75cm}>{\raggedright\arraybackslash}p{2.1cm}>{\raggedright\arraybackslash}p{12.9cm}@{}}
\toprule
No. & Element & Equations\\\midrule
(E1) & Electrolyte & $\displaystyle \frac{\partial(\varepsilon_e c_e)}{\partial t}=\frac{\partial}{\partial x}\Big(D_e^\mathrm{eff}\frac{\partial c_e}{\partial x}\Big)+\frac{1-t_+}{F}j^{Li}$,\quad $\displaystyle \frac{\partial}{\partial x}\Big(\kappa^\mathrm{eff}\frac{\partial \phi_e}{\partial x}+\kappa_D^\mathrm{eff}\frac{\partial \ln c_e}{\partial x}\Big)+j^{Li}{+j_\mathrm{dl}}=0$\\[7pt]
(E2) & Solid & $\displaystyle \frac{\partial}{\partial x}\Big(\sigma^\mathrm{eff}\frac{\partial \phi_s}{\partial x}\Big)-j^{Li}{-j_\mathrm{dl}}=0$,\quad $\displaystyle \frac{\partial(\varepsilon_s\bar c_s)}{\partial t}=-\frac{j^{Li}}{F}$\\[7pt]
(E3) & Particle (quartic) & $\displaystyle \frac{\mathrm{d}\bar q}{\mathrm{d}t}=-\frac{30D_s}{r_s^2}\bar q-\frac{45}{2}\frac{N}{r_s^2}$,\quad $\displaystyle \frac{35D_s}{r_s}(c_{se}-\bar c_s)-8D_s\bar q=-N$,\quad $N=j^{Li}/(a_sF)$, $a_s=3\varepsilon_s/r_s$\\[7pt]
(E4) & Interface: reaction, {double layer} and {cathode surface film} & $\displaystyle j^{Li}=a_s i_0\Big[\exp\Big(\frac{\alpha F\eta}{RT}\Big)-\exp\Big(-\frac{\alpha F\eta}{RT}\Big)\Big]$,\quad $i_0=k\,c_e^{1/2}\big[{c^{\ast}}(c_{s,\max}-{c^{\ast}})\big]^{1/2}$,\quad $\eta=\phi_s-\phi_e-U{-v_f}$,\quad $\displaystyle {j_\mathrm{dl}=a_s\Cdl\frac{\partial(\phi_s-\phi_e-v_f)}{\partial t}}$,\quad $\displaystyle {C_f\frac{\partial v_f}{\partial t}+\frac{v_f}{R_f}=\frac{j^{Li}+j_\mathrm{dl}}{a_s}}$, $v_f=0$ in the anode\\[7pt]
(E5) & Anode potential & $U=U_-(\vartheta_-)$ \cite{Teodorescu2026P1}\\[7pt]
(E6) & Cathode potential, with {branch and shell terms} & $\displaystyle U=U_+(\vartheta)=U_\mathrm{eq}(\vartheta){+\sum_{k=1}^{K}a_k\,b(\vartheta,m_k)\,m_k-\eta_\mathrm{sh}}$,\quad {${b=1}$ for ${m_k\ge0}$,\quad ${b=1+\beta(\vartheta-1/2)+\gamma \xi^2}$ for ${m_k<0}$, ${\xi=\max\big(0,(\vartheta-\vartheta_1)/(1-\vartheta_1)\big)}$};\quad beyond $\vartheta_1$: $U_\mathrm{eq}-A\big((\vartheta-\vartheta_1)/w\big)^n$\\[7pt]
(E7) & {Branch populations} & ${\displaystyle \frac{\mathrm{d}m_k}{\mathrm{d}t}=\chi\,|r_\vartheta|\,\big(-\mathrm{sgn}\,r_\vartheta-m_k\big)-\frac{m_k}{\tau_k}}$,\quad ${k=1\ldots K}$,\quad ${\tau_k=1,3,10,\ldots,3\times10^4}$~s,\quad ${\chi=\chi_l}$ for ${r_\vartheta>0}$, ${\chi_d}$ for ${r_\vartheta<0}$\\[7pt]
(E8) & {Resistive lithiated shell} & ${\displaystyle \eta_\mathrm{sh}=\sum_{j=1}^{3}e_j}$,\quad ${\displaystyle \frac{\mathrm{d}e_j}{\mathrm{d}t}=\frac{1}{\tau_j}\Big(\frac{R_\mathrm{sh}}{3}\Big(\frac{\bar\vartheta}{\vartheta_n}\Big)^{\mu}\Big(\frac{r_\vartheta^+}{r_1}\Big)^{\nu}\big(1-e^{-Z^+/Z_c}\big)-e_j\Big)}$,\quad ${\tau_j=\tau_\mathrm{sh}/f,\ \tau_\mathrm{sh},\ f\,\tau_\mathrm{sh}}$,\quad ${\displaystyle\frac{\mathrm{d}Z}{\mathrm{d}t}=r_\vartheta-\frac{Z}{\tau_Z}}$,\quad ${x^{+}=\max(x,0)}$\\[7pt]
(E9) & Heat & $\displaystyle q=j^{Li}\Big(\phi_s-\phi_e-U_\mathrm{eq}(\bar\vartheta)+T\frac{\partial U}{\partial T}\Big)+\sigma^\mathrm{eff}\Big(\frac{\partial\phi_s}{\partial x}\Big)^2+\kappa^\mathrm{eff}\Big(\frac{\partial\phi_e}{\partial x}\Big)^2+\kappa_D^\mathrm{eff}\frac{\partial\ln c_e}{\partial x}\frac{\partial\phi_e}{\partial x}$\\[7pt]
(E10) & Two-node thermal & $\displaystyle C_r\frac{\mathrm{d}T_r}{\mathrm{d}t}=\int_\mathrm{roll}q\,\mathrm{d}V+I^2R_{s,r}-\frac{T_r-T_c}{R_\mathrm{int}}$,\quad $\displaystyle C_c\frac{\mathrm{d}T_c}{\mathrm{d}t}=\frac{T_r-T_c}{R_\mathrm{int}}+I^2R_c-hA(T_c-T_\infty)$, $R_c$ contact heat outside the voltage sensing\\[7pt]
(E11) & Terminal & $V=\phi_s(x_\mathrm{Al})-\phi_s(x_\mathrm{Cu})-IR_s$, with $R_{s,r}$ the part of $R_s$ inside the roll; coefficients Arrhenius in $T_r$\\[7pt]
\bottomrule
\end{tabular}
\end{table}

\paragraph{Step 1: separation of scales.} The repeating unit is \SI{148}{\micro\metre} thick; the electrode sheet is \SI{5.37}{\metre} long and \SI{71}{\milli\metre} high, and the in-plane quantities vary over millimetres (thermal spreading of a short) to metres (current redistribution between tabs, decay length $\lambda=\sqrt{\mathrm{ASR}/(R_{\square,\mathrm{Al}}+R_{\square,\mathrm{Cu}})}$ of \SIrange{0.5}{2.8}{\metre}). The ratio of $10^{-3}$ to $10^{-4}$ allows the multi-scale multi-domain split of \cite{Kim2011MSMD}: at each point $(s,z)$ of the unrolled sheet, the through-thickness problem (E1)--(E9) is solved on its own coordinate $x$, and the points are coupled only through the foils and the temperature. Within a column the temperature is uniform: heat crosses \SI{148}{\micro\metre} in about \SI{30}{\milli\second}, much faster than the coupling step.

\paragraph{Step 2: the foils become two-dimensional fields.} In (E2) the half foils of the repeating unit are single control volumes with the potential $\phi_s$. Integrating the charge balance of each foil over its thickness $\delta$, with the stack current $j(s,z)$ leaving the foil face, gives the in-plane equations (\ref{eq:sheet}) for $\phi_{\mathrm{Al}}(s,z)$ and $\phi_{\mathrm{Cu}}(s,z)$, with the sheet conductance $\sigma\delta$. The column boundary conditions become $\phi_s(x_{\mathrm{Al}})=\phi_{\mathrm{Al}}(s,z)$ and $\phi_s(x_{\mathrm{Cu}})=\phi_{\mathrm{Cu}}(s,z)$. The terminal condition (E11) is replaced by the tabs: conductances (\SI{0.30}{\milli\ohm} per Al tab, \SI{0.65}{\milli\ohm} per Ni tab) from the foil edge at the tab positions to the collector disks, whose potentials give the terminal voltage. The part of $R_s$ outside the roll (terminals and disks, \SI{3.2}{\milli\ohm}) stays lumped.

\paragraph{Step 3: columns grouped in patches.} A column per sheet node would mean \num{10200} MT-TDFN columns of 193 unknowns each. The electrochemical state varies slowly in-plane (current density within $\pm$11\% in case B), so the sheet is divided into $16\times2$ patches along $s$ and $z$ and one column is solved per patch, at the patch-mean current and temperature. Between patch and sheet, each column is represented by its linearisation $j=(\phi_{\mathrm{Al}}-\phi_{\mathrm{Cu}}-U_{\mathrm{eff}})/r_{\mathrm{eff}}$ at the current step; the sheet and the thermal grid stay at their own, finer resolution.

\paragraph{Step 4: the two-node thermal model becomes a field.} The roll node of (E10) is replaced by the anisotropic heat equation (\ref{eq:heat}) on the real geometry, and the can node by the can, end disks, insulators, welds and mandrel as solid regions; the surface term $hA(T_c-T_\infty)$ becomes a boundary condition with coefficient $h$ on the can surface, and the contact heat $I^2R_c$ is placed in the terminal region. The column heat (E9), integrated over $x$, is an areal source $q_A(s,z)$; the spiral map (\ref{eq:spiral}) places it in the thermal cell of its wrap as $q=q_A/p$. The heat capacities $C_r$ and $C_c$ of (E10) are recovered as the sums over the regions (\SI{293}{\joule\per\kelvin} against \SI{277}{\joule\per\kelvin} identified \cite{Teodorescu2026P1}).

Table~\ref{tab:levels} summarises the resulting discretisation.

\begin{table}[t]
\centering\small
\caption{Discretisation of the three-dimensional model, by level.}
\label{tab:levels}
\setlength{\tabcolsep}{4pt}
\begin{tabular}{@{}>{\raggedright\arraybackslash}p{2.6cm}>{\raggedright\arraybackslash}p{2.9cm}>{\raggedright\arraybackslash}p{2.0cm}>{\raggedright\arraybackslash}p{5.0cm}r@{}}
\toprule
Level & Coordinates & Equations & Grid & Size \\
\midrule
Repeating unit (column) & $x$, \SI{148}{\micro\metre} & (E1)--(E9) & 17 volumes (Cu 1, anode 6, sep.\ 3, cathode 6, Al 1) & 193 unknowns \\
Patches (slices) & $s\times z$ & one column each & $16$ along $s$ $\times$ 2 heights & 32 columns \\
Electrode sheet & $s\times z$, \SI{5.37}{\metre} $\times$ \SI{71}{\milli\metre} & (\ref{eq:sheet}), tabs & FV, 1--\SI{8}{\milli\metre} along $s$, 12 heights & \num{10200} nodes \\
Spiral map & $s\to(r,\theta)$ & (\ref{eq:spiral}) & sampled every \SI{1}{\milli\metre} & 64.7 turns \\
Thermal field & $r\times\theta\times z$ & (\ref{eq:heat}) & 1 cell per wrap, \SI{2}{\milli\metre} in-plane, $69\times48\times48$ & \num{158976} cells \\
Short patch & local $(\theta,z)$ & (\ref{eq:heat}) & refined to \SIrange{0.125}{0.5}{\milli\metre} & local \\
Time & $t$ & operator splitting & $\Delta t=\SI{10}{\second}$ (8 substeps in a column if needed); $r_{\mathrm{eff}}$ every 5 steps & \\
\bottomrule
\end{tabular}
\end{table}

\subsection{Three-dimensional model equations}

The model has three coupled levels.

\paragraph{Electrode sheet.} The unrolled electrode is a sheet with coordinates $s$ (along the winding, $0\le s\le L_e$) and $z$ (height). The Al and Cu foil potentials obey
\begin{equation}
\nabla_{sz}\cdot\left(\sigma_{\mathrm{Al}}\delta_{\mathrm{Al}}\nabla_{sz}\phi_{\mathrm{Al}}\right) = j, \qquad
\nabla_{sz}\cdot\left(\sigma_{\mathrm{Cu}}\delta_{\mathrm{Cu}}\nabla_{sz}\phi_{\mathrm{Cu}}\right) = -j,
\label{eq:sheet}
\end{equation}
where $\sigma\delta$ is the sheet conductance of each foil and $j(s,z)$ the local current density through the electrode stack (positive on discharge). The tabs enter as conductances from the foil edge to the terminal disks at their measured positions. The sheet is discretised by finite volumes with \num{10200} nodes, refined to \SI{1}{\milli\metre} at the tabs.

\paragraph{Local MT-TDFN columns.} At each sheet patch, the through-thickness electrochemistry is the MT-TDFN model of \cite{Teodorescu2026MTTDFN}: a thermal DFN model \cite{Teodorescu2026P1} extended with electrode double layers, a cathode surface film, a particle ensemble with branch switching and hysteresis, and a resistive shell. Each column is isothermal at the local temperature of the three-dimensional field. It exchanges three quantities with the sheet: an effective open-circuit potential $U_{\mathrm{eff}}$ and area resistance $r_{\mathrm{eff}}$ (linearisation, $j=(\phi_{\mathrm{Al}}-\phi_{\mathrm{Cu}}-U_{\mathrm{eff}})/r_{\mathrm{eff}}$), the advanced state for the patch-mean current, and the column heat (reaction, reversible, electrolyte and solid ohmic). In this work the sheet is divided into $16\times2$ patches along $s$ and $z$.

\paragraph{Thermal field on the cylinder.} Temperature is solved on the real geometry in $(r,\theta,z)$,
\begin{equation}
\rho c_p\,\frac{\partial T}{\partial t} = \frac{1}{r}\frac{\partial}{\partial r}\!\left(r k_\perp \frac{\partial T}{\partial r}\right) + \frac{1}{r^2}\frac{\partial}{\partial\theta}\!\left(k_\parallel\frac{\partial T}{\partial\theta}\right) + \frac{\partial}{\partial z}\!\left(k_\parallel\frac{\partial T}{\partial z}\right) + q,
\label{eq:heat}
\end{equation}
with through-stack conductivity $k_\perp=\SI{1.05}{\watt\per\metre\per\kelvin}$ and in-plane conductivity $k_\parallel=\SI{22.2}{\watt\per\metre\per\kelvin}$ in the roll. The end disks, insulators, welds, mandrel and can are separate solid regions; the can exchanges heat with the surroundings through a heat-transfer coefficient $h$. Heat generated on the sheet at $(s,z)$ is placed at its real position by the Archimedean spiral map
\begin{equation}
r(s)=\sqrt{r_0^2+\frac{p\,s}{\pi}},\qquad \theta(s)=\frac{2\pi\,(r(s)-r_0)}{p},
\label{eq:spiral}
\end{equation}
with pitch $p=\SI{302.5}{\micro\metre}$ and inner radius $r_0=\SI{3.16}{\milli\metre}$, sampled at \SI{1}{\milli\metre}. The map gives a spiral length of \SI{5.26}{\metre} to the bore, 2\% below the measured \SI{5.37}{\metre}. Eq.~(\ref{eq:heat}) is discretised by finite volumes, integrated by backward Euler and solved by algebraic-multigrid-preconditioned conjugate gradients.

\paragraph{Coupling.} Each time step: a trial step of every column gives $U_{\mathrm{eff}}$ (and every five steps a perturbed trial gives $r_{\mathrm{eff}}$); the sheet (\ref{eq:sheet}) is solved for $j$; the columns are advanced; their heat and the foil Joule heat are mapped to the thermal grid; the temperature is returned to the columns. Generated heat equals $I\,(U-V)$ to round-off. The part of the series resistance outside the roll (terminals and disks, \SI{3.2}{\milli\ohm}) is kept as a lumped term whose heat goes to the can wall.

\subsection{Mesh and resolution}

A short is a heat source of sub-millimetre to millimetre size in a strongly anisotropic medium. The thermal diffusion length $L=\sqrt{\alpha t}$ is \SIrange{1.5}{2.1}{\milli\metre} through the stack and \SI{11}{\milli\metre} in-plane after \SI{10}{\second}, and \SIrange{3.7}{5.2}{\milli\metre} and \SI{26}{\milli\metre} after \SI{60}{\second}. The hotspot is therefore a flattened ellipsoid, thin radially and long along the winding and the height.

The mesh study (Table~\ref{tab:mesh}) shows that one cell per wrap radially is sufficient: two cells per wrap change the peak by 1.3\%, because the layers within a wrap equalise in about \SI{10}{\milli\second}. The in-plane size matters: the peak converges only when the grid resolves the footprint of the short. The signals at the can converge already on the coarse grid. The model therefore uses a global grid of one cell per wrap and \SI{2}{\milli\metre} in-plane ($69\times48\times48$, \num{159000} cells) and a locally refined patch at the short down to \SI{0.125}{\milli\metre}. In the refined patch, the peak changes by 2\% between \SI{0.5}{\milli\metre} and \SI{0.125}{\milli\metre} for a \SI{1}{\milli\metre} footprint.

\begin{table}[t]
\centering
\caption{Mesh study for a \SI{1}{\watt} short of \SI{2}{\milli\metre} footprint at mid-radius, $h=\SI{20}{\watt\per\square\metre\per\kelvin}$. Temperature rise per watt.}
\label{tab:mesh}
\begin{tabular}{lrrrr}
\toprule
Grid ($r\times\theta\times z$) & Cells & Peak, \SI{60}{\second} & Peak, steady & Can side, \SI{60}{\second} \\
 & & (\si{\kelvin\per\watt}) & (\si{\kelvin\per\watt}) & (\si{\kelvin\per\watt}) \\
\midrule
$44\times48\times48$ & \num{101376} & 9.75 & 13.4 & 0.133 \\
1 per wrap, \SI{2}{\milli\metre} & \num{158976} & 10.7 & 14.4 & 0.133 \\
1 per wrap, \SI{1}{\milli\metre} & \num{549792} & 15.9 & 19.7 & 0.133 \\
2 per wrap, \SI{1}{\milli\metre} & \num{1067712} & 16.2 & 19.9 & 0.133 \\
\bottomrule
\end{tabular}
\end{table}

\subsection{Verification and validation}

The thermal solver reproduces the analytic solution of a heated cylinder to \SI{1e-4}{\kelvin} on a \SI{4.5}{\kelvin} rise and conserves energy to a relative \num{1e-12}. The heat capacity of the meshed cell is \SI{293}{\joule\per\kelvin}, against \SI{281}{\joule\per\kelvin} from the parts list and \SI{277}{\joule\per\kelvin} identified on the bench \cite{Teodorescu2026P1}.

\begin{figure}[t]
\centering
\includegraphics[width=0.85\textwidth]{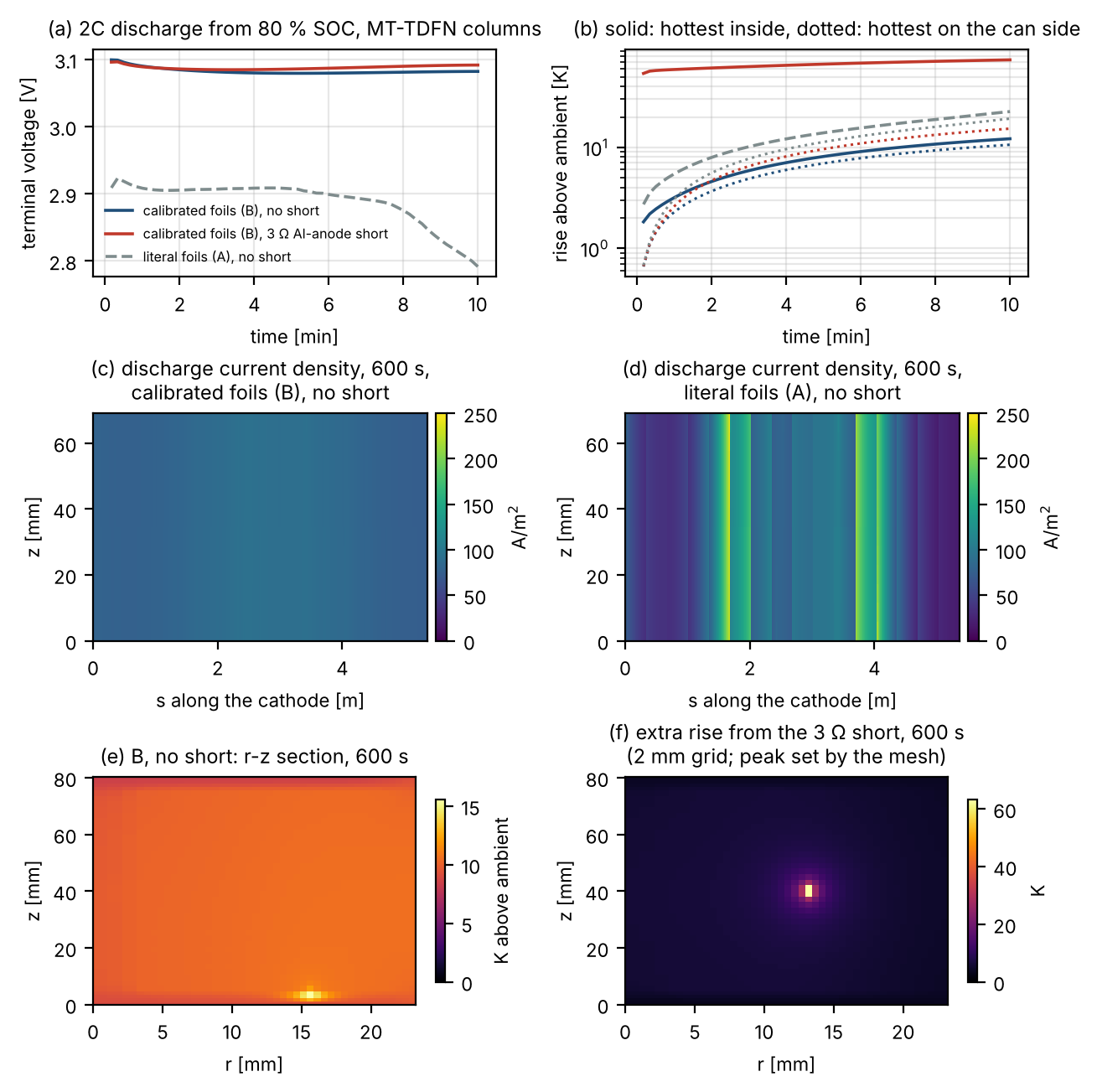}
\caption{Coupled sheet--MT-TDFN--thermal model, 2C discharge from 80\% SOC. (a) Terminal voltage for calibrated foils (B) with and without a \SI{3}{\ohm} Al--anode short, and literal foils (A). (b) Hottest point inside the roll (solid) and on the can side (dotted). (c, d) Current density on the cathode sheet at \SI{600}{\second}, cases B and A. (e) $r$--$z$ section of the temperature rise, case B, no short. (f) Extra rise from the \SI{3}{\ohm} short (\SI{2}{\milli\metre} grid; peak limited by the mesh).}
\label{fig:coupled}
\end{figure}

The current-collection geometry is the main open question of the model. With the foils and tabs exactly as reported by the teardown (case A), the foil path alone gives \SIrange{8}{11}{\milli\ohm}, comparable to the measured \SI{60}{\second} pulse resistance of \SI{11}{\milli\ohm}; the current density along the cathode then varies from 19 to \SI{246}{\ampere\per\square\metre} at 2C, and the terminal voltage at 2C is \SI{0.3}{\volt} below the bench (Fig.~\ref{fig:coupled}a,d). Either the cell has more tab contact than the teardown lists, or the effective foil conductance is higher. In case B, the foil conductance is calibrated so that the collection resistance matches the series-resistance share identified in \cite{Teodorescu2026P1}; the current density is then uniform within $\pm$11\% and the hottest point is at the base, over the live anode tab at $r=\SI{15.6}{\milli\metre}$ (Fig.~\ref{fig:coupled}c,e). Both cases are carried through the short-circuit study; case B is the reference. The heat in case B at 2C (\SI{6.6}{\watt}) is about 30\% below the bench estimate; the particle-ensemble and hysteresis terms, switched off in these runs, are the first suspect.

The axial and end-hardware heat paths (tabs, welds, insulator and collector disks), which a uniformly cooled cell does not exercise, are not yet validated by measurement. A test with a known external hotspot is prepared: a heater under a foam cap at seven positions on the cell (Fig.~\ref{fig:exploded}d; Section~\ref{sec:future}). With a foam cap alone on the positive end, the model predicts that the difference between the thermocouples at the two ends rises only from 0.1 to \SI{0.5}{\kelvin} at 1C and from 0.4 to \SI{1.7}{\kelvin} at 2C; a heater under the cap gives a larger, position-dependent signal.

\section{Micro short-circuit modelling and the module twin}
\label{sec:short}

\subsection{Physics of a soft short}

A short is a resistive bridge of resistance $R_{\mathrm{sc}}$ between two layers of the stack. Four types are distinguished \cite{Santhanagopalan2009}: anode--cathode, Al foil--anode, Cu foil--cathode and Al--Cu. In the sheet model a short is a conductance between the two layers at position $(s,z)$, with a footprint $w\times w$; its side matters, because on the outer face of a wrap the short connects to the anode of the next wrap. The power $P_{\mathrm{sc}}=I_{\mathrm{sc}}^2R_{\mathrm{sc}}$ is released in the footprint. At \SI{3.3}{\volt}, $R_{\mathrm{sc}}=\SI{1}{\ohm}$ gives about \SI{11}{\watt}, \SI{10}{\ohm} \SI{1.1}{\watt} and \SI{100}{\ohm} \SI{0.11}{\watt}. Shorts above about \SI{4}{\watt} are outside the soft-short scope of this paper; escalation to thermal runaway is not modelled.

\paragraph{Electrical fingerprint.} Seen from the terminals, a cell with a short is a two-port (terminal, short). With the open-circuit voltage $U$, terminal current $i$ (positive on discharge) and frequency-dependent impedances,
\begin{equation}
I_{\mathrm{sc}} = \frac{U - Z_{\mathrm{tr}}\,i}{R_{\mathrm{sc}}+Z_{\mathrm{th}}},\qquad
V = U - Z_{\mathrm{cell}}\,i - Z_{\mathrm{tr}}\,I_{\mathrm{sc}},
\label{eq:twoport}
\end{equation}
where $Z_{\mathrm{cell}}$ is the cell impedance, $Z_{\mathrm{th}}$ the impedance seen by the short and $Z_{\mathrm{tr}}$ the transfer impedance. The position enters only through $Z_{\mathrm{th}}$ and $Z_{\mathrm{tr}}$; the nonlinearity in $R_{\mathrm{sc}}$ comes from closing the short port. Eq.~(\ref{eq:twoport}) agrees with a direct sheet solve to \num{1e-9}. $Z_{\mathrm{th}}$ and $Z_{\mathrm{tr}}$ were computed on the sheet for \num{1600} positions (every \SI{10}{\milli\metre} along $s$, three heights, both sides) and seven frequencies from DC to \SI{1}{\kilo\hertz}, for both foil cases.

\begin{figure}[t]
\centering
\includegraphics[width=0.85\textwidth]{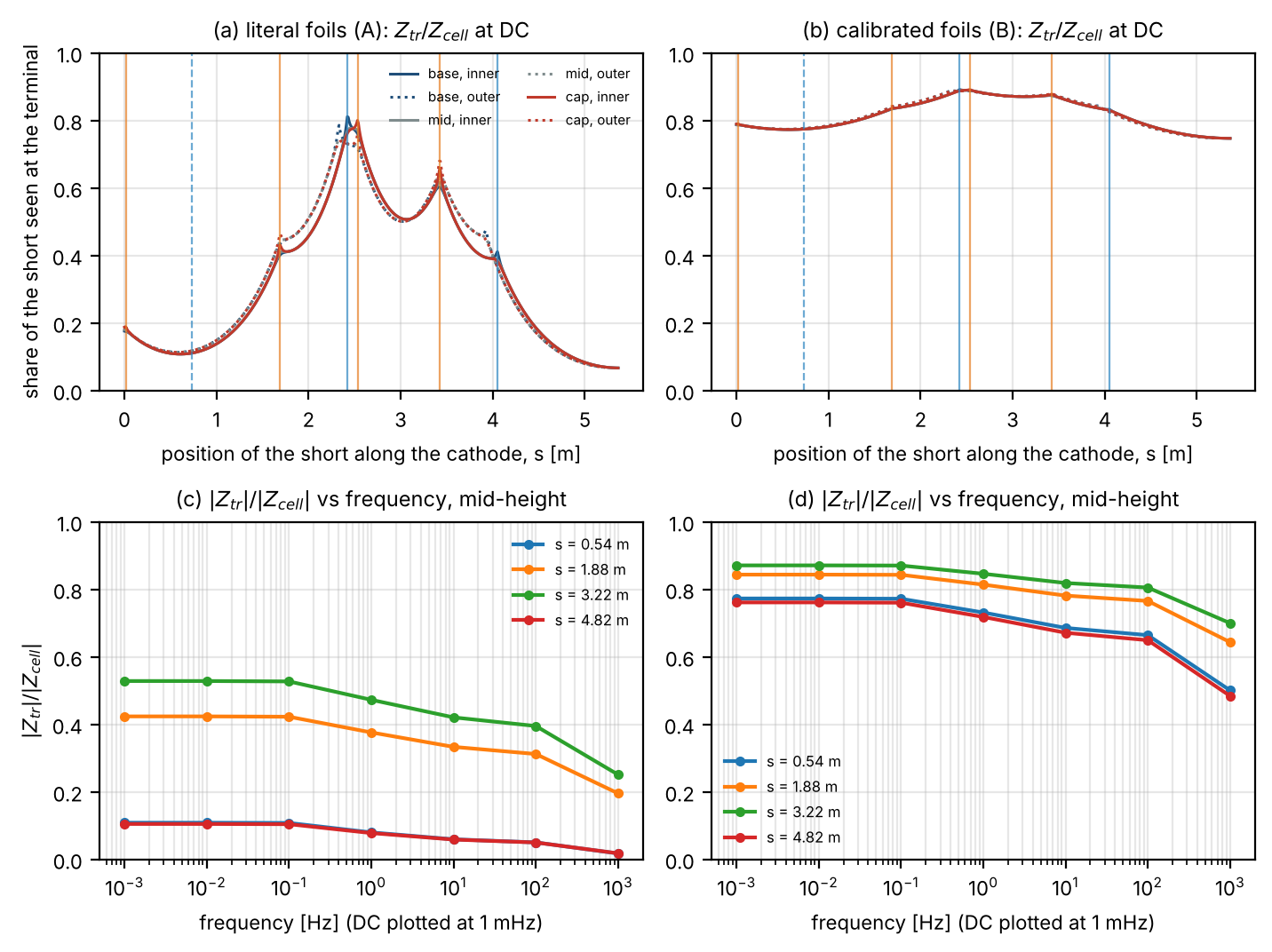}
\caption{Electrical fingerprint of a short by position. (a, b) Share of the short seen at the terminal, $Z_{\mathrm{tr}}/Z_{\mathrm{cell}}$ at DC, along the cathode for literal (A) and calibrated (B) foils; vertical lines: cathode (orange) and anode (blue, dashed: disconnected) tab positions. (c, d) Frequency dependence at four positions, mid-height.}
\label{fig:fingerprint}
\end{figure}

The share of the short seen at the terminal, $Z_{\mathrm{tr}}/Z_{\mathrm{cell}}$, is 0.07--0.81 in case A and 0.75--0.89 in case B (Fig.~\ref{fig:fingerprint}). It peaks at the tabs and falls far from them; height and side hardly matter. For soft shorts ($Z_{\mathrm{th}}=\SIrange{4}{38}{\milli\ohm}\ll R_{\mathrm{sc}}$), the leakage current and the charge lost are almost independent of position. Position affects mainly the voltage step at onset and the frequency response.

\begin{figure}[t]
\centering
\includegraphics[width=0.85\textwidth]{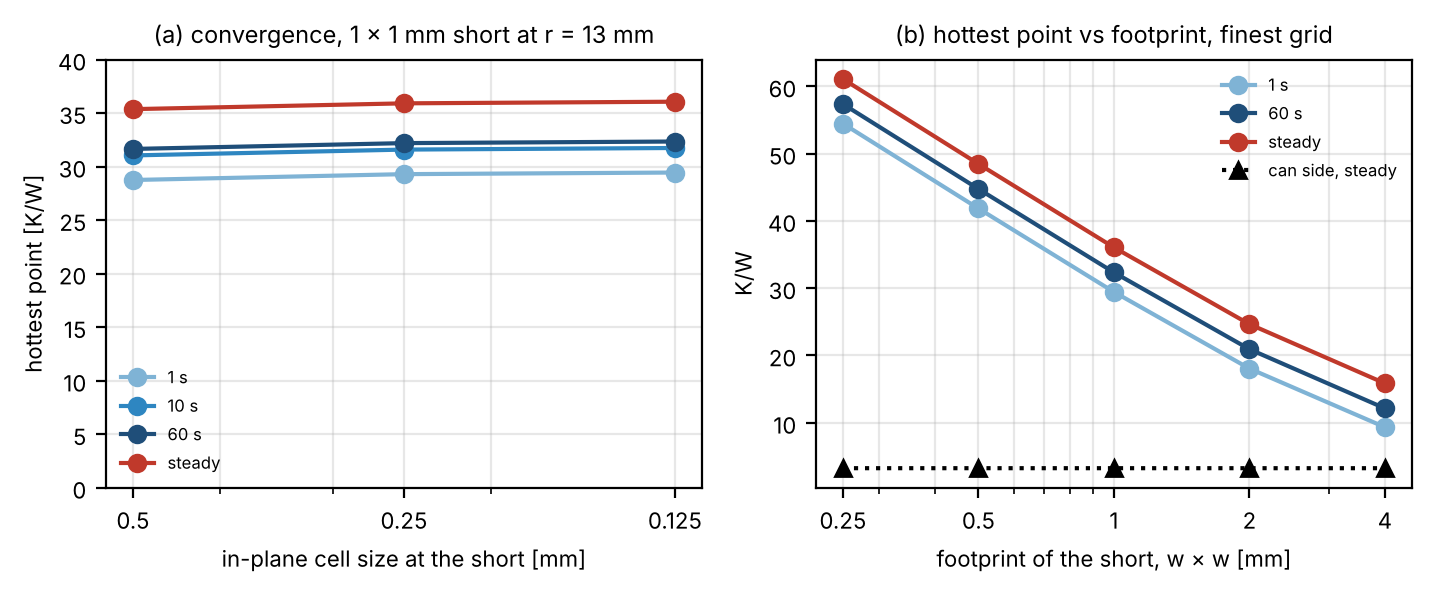}
\caption{Hotspot of a \SI{1}{\watt} short at $r=\SI{13}{\milli\metre}$, mid-height. (a) Convergence of the peak with the in-plane cell size at the short, \SI{1}{\milli\metre} footprint. (b) Peak against footprint on the finest grid; triangles: hottest point on the can side, steady.}
\label{fig:patch}
\end{figure}

\paragraph{Thermal response and footprint.} Because Eq.~(\ref{eq:heat}) is linear for prescribed properties, the hotspot of any short history $P_{\mathrm{sc}}(t)$ is a convolution with the unit step response $G$ of its location,
\begin{equation}
\Delta T(\mathbf{x},t) = \int_0^t \frac{\partial G(\mathbf{x},t-\tau)}{\partial t}\,P_{\mathrm{sc}}(\tau)\,\mathrm{d}\tau .
\label{eq:duhamel}
\end{equation}
The refined-patch study (Fig.~\ref{fig:patch}) shows that the peak is set by the footprint, while the can-side signal is not: from a \SI{4}{\milli\metre} to a \SI{0.25}{\milli\metre} footprint, the steady peak rises from 16 to \SI{61}{\kelvin\per\watt}, and the can side stays at \SI{3.25}{\kelvin\per\watt}. Most of the local rise appears within the first second; a \SI{1}{\second}, \SI{3.6}{\watt} short in a \SI{1}{\milli\metre} spot gives a local spike of about \SI{100}{\kelvin} that does not reach the can. Peaks are therefore reported as a function of footprint.

\begin{figure}[t]
\centering
\includegraphics[width=\textwidth]{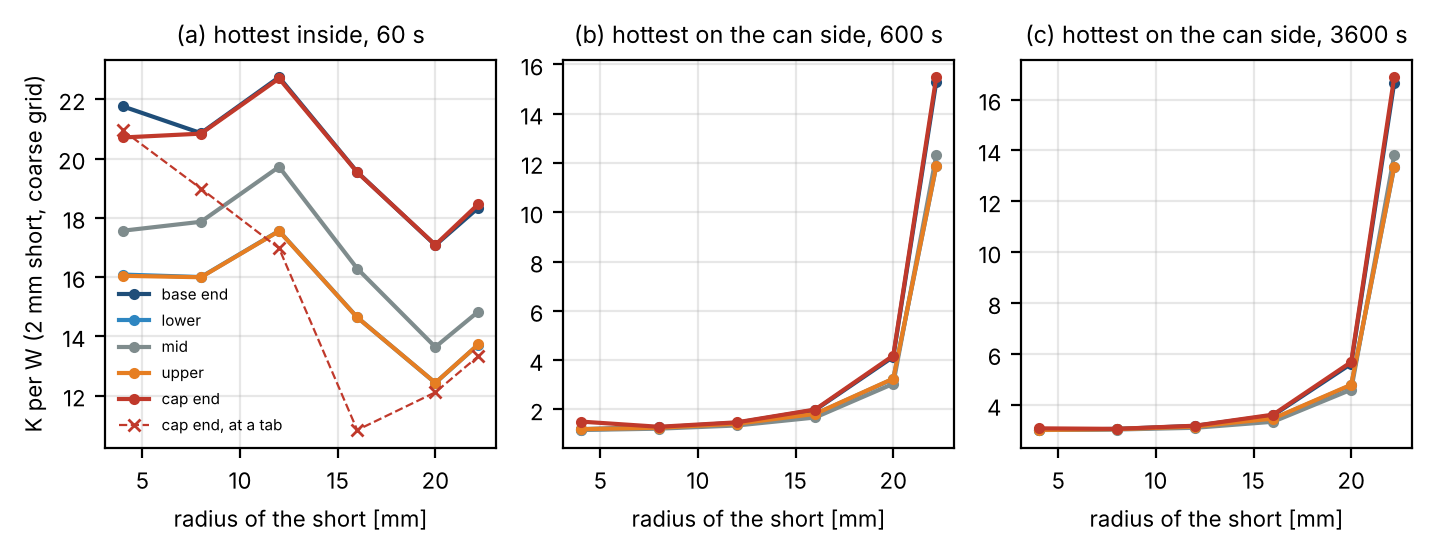}
\caption{Response library, \SI{2}{\milli\metre} short, coarse grid: (a) hottest point inside after \SI{60}{\second}; (b, c) hottest point on the can side after 600 and \SI{3600}{\second}, against the radius of the short, for five heights and at a cathode tab.}
\label{fig:library}
\end{figure}

A response library stores the unit step response to \SI{3600}{\second} at six radii (4, 8, 12, 16, 20, \SI{22.2}{\milli\metre}) and five heights, plus six entries at the tab angle at the cap end (36 entries). Fig.~\ref{fig:library} summarises it. After \SI{60}{\second}, the hottest point inside is \SIrange{12}{23}{\kelvin\per\watt} for a \SI{2}{\milli\metre} short, higher near the ends than at mid-height and lower at a tab. After \SI{600}{\second}, the hottest point on the can side is \SIrange{1.2}{2}{\kelvin\per\watt} for $r\le\SI{16}{\milli\metre}$ and \SIrange{12}{15}{\kelvin\per\watt} at the outer wrap. Only shorts in the outer few wraps would be visible to a sensor on the can directly over them, and a module with two NTCs has no such sensor. Detection must be electrical.

\subsection{Module twin and training data}

\begin{figure}[t]
\centering
\includegraphics[width=0.85\textwidth]{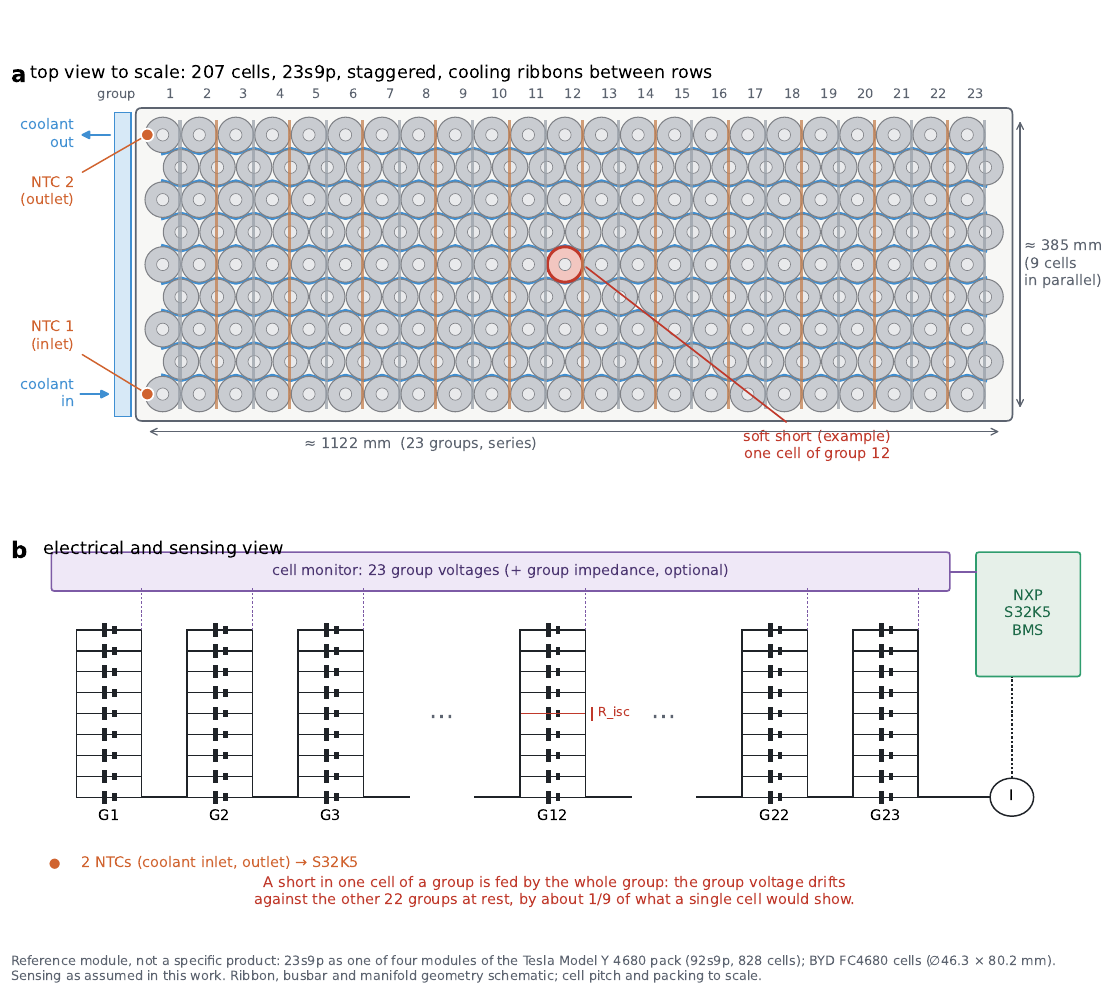}
\caption{Reference module. (a) Top view to scale: 207 cells, 23s9p, staggered, cooling ribbons between rows, two NTCs. (b) Electrical and sensing view: a short in one cell of a group is fed by the whole group.}
\label{fig:module}
\end{figure}

The reference module (Fig.~\ref{fig:module}) is a 23s9p arrangement of 207 FC4680 cells, one of four modules of a 92s9p pack, with serpentine cooling ribbons between rows and two NTCs at the coolant inlet and outlet. The BMS measures the 23 group voltages and the module current.

Each cell of the module twin is an equivalent circuit (OCV, $R_0=\SI{6}{\milli\ohm}$, one RC branch with \SI{3}{\milli\ohm} and \SI{30}{\second}, Arrhenius temperature dependence) with a core and a can thermal node (\SI{250}{} and \SI{31}{\joule\per\kelvin}, \SI{0.49}{\kelvin\per\watt} between them) cooled by the ribbons. Cell-to-cell spread is 1\% in capacity, 3\% in resistance and 0.5\% in initial SOC. A short is the two-port (\ref{eq:twoport}) with $Z_{\mathrm{th}}$ and $Z_{\mathrm{tr}}$ drawn from the fingerprint library (both foil cases pooled); its hotspot follows from Eq.~(\ref{eq:duhamel}) and the response library, scaled for the footprint. Group voltages are measured with \SI{0.3}{\milli\volt} noise and \SI{0.1}{\milli\volt} resolution at \SI{1}{\hertz}; the NTCs with \SI{0.05}{\kelvin} noise.

The scenario generator draws two-hour scenarios with random and drive-cycle-like load profiles (constant current, pulses, rest) kept within 12--97\% SOC. In 60\% of the scenarios one cell has a short with $R_{\mathrm{sc}}$ log-uniform between \SI{0.3}{\ohm} and \SI{3}{\kilo\ohm}, at a random cell, position, type and footprint, either permanent, transient (\SI{1}{\second} to \SI{15}{\minute}) or intermittent. The sets contain \num{1536} training, 256 validation and 512 test scenarios; 64 scenarios of two hours are generated in about \SI{22}{\second}.

\section{Sensorless short detection with a physics-informed two-rate GRU}
\label{sec:gru}

The detector is the second contribution of this work. It uses only what a standard BMS measures in a 23s9p module: the 23 group voltages and the module current at \SI{1}{\hertz}. The two NTCs are not used, because they cannot see a short inside a cell (Section~\ref{sec:short}). The detector is a chain of three stages, each removing a part of the signal that is not caused by a short (Fig.~\ref{fig:arch}):
\begin{enumerate}
\item referencing each group voltage to the module median, which removes everything common to the groups;
\item a physics-based observer per group, which separates the part of the voltage that follows the current from a slowly varying offset;
\item one small recurrent network with two clocks (a two-rate GRU), which decides from the history of the offsets whether a group is losing charge.
\end{enumerate}
The first two stages are fixed equations with no trained parameters; the network sees only what they leave.

\subsection{Detection floor}

A permanent short of resistance $R$ in one cell drains the group of $N_p$ cells of capacity $Q$ at the leakage current $I_{\mathrm{sc}}\approx U/R$. Relative to the other groups, the group voltage at rest then drifts by
\begin{equation}
\Delta V(t) \approx \frac{\partial U}{\partial\,\mathrm{SOC}}\;\frac{U\,t}{R\,N_p\,Q}.
\label{eq:floor}
\end{equation}
For the FC4680 on the LFP plateau ($\partial U/\partial\mathrm{SOC}\approx\SI{60}{\milli\volt}$ per unit SOC, $N_pQ=\SI{139}{\ampere\hour}$), a \SI{1}{\ohm} short gives about \SI{3}{\milli\volt} in two hours, \SI{3}{\ohm} about \SI{1}{\milli\volt} and \SI{10}{\ohm} about \SI{0.3}{\milli\volt}; off the plateau the slope, and with it the drift, is larger. At onset, the short also causes a step $\Delta V_0\approx (Z_{\mathrm{tr}}/Z_{\mathrm{cell}})\,I_{\mathrm{sc}}R_g$, with the group resistance $R_g\approx\SI{1.2}{\milli\ohm}$: about \SI{3}{\milli\volt} for \SI{1}{\ohm} and \SI{0.3}{\milli\volt} for \SI{10}{\ohm}. Both signals are of the order of the measurement noise (\SI{0.3}{\milli\volt} rms per sample) and of the group-to-group differences caused under load by the resistance spread of the cells (\SIrange{1}{2}{\milli\volt}). Eq.~(\ref{eq:floor}) therefore sets the expectation that detection within two hours is feasible to a few ohms, not to hundreds, and that it is a problem of separating signals of millivolts, not of resolving them.

\subsection{Signals, error sources and what cancels}
\label{sec:errors}

The detector separates a short from the other causes of group-voltage differences by how they depend on the groups, the current and time (Table~\ref{tab:errors}).

\begin{table}[t]
\centering\small
\caption{Causes of group-voltage differences in a 23s9p module and how the detector separates them from a short.}
\label{tab:errors}
\setlength{\tabcolsep}{4pt}
\begin{tabular}{@{}>{\raggedright\arraybackslash}p{4.6cm}>{\raggedright\arraybackslash}p{4.0cm}>{\raggedright\arraybackslash}p{6.0cm}@{}}
\toprule
Cause & Signature & Handled by \\
\midrule
Load, OCV, module temperature, common-mode noise and reference drift of the cell monitor & equal in all groups & referencing to the module median (exact) \\
Resistance spread of cells, busbars and welds; its temperature dependence & proportional to the current, differs by group & observer term $r_g I_c$ \\
Static offset and gain errors of the channels, initial SOC differences & constant per group & absorbed in the offset $c_g$; only changes of $c_g$ over 5 and 30 min are used \\
White measurement noise (\SI{0.3}{\milli\volt} rms) & random, zero mean & RLS averaging (\SI{15}{\minute}), \SI{10}{\second} means in the slow cell, \SI{60}{\second} persistence of the alarm \\
\textbf{Short}: onset step and steady charge loss & one group; a step, then a monotonic fall of $c_g$ that does not recover & recognised by the two-rate GRU \\
Slow channel drift (temperature of the monitor), balancing currents, entropic OCV change with a coolant gradient & one group, slow, can be monotonic & not separable in principle; tested in Section~\ref{sec:noise}; see the mitigations there \\
\bottomrule
\end{tabular}
\end{table}

Temperature enters stage 1 only indirectly. The cell resistance depends on temperature (Arrhenius), and its effect under load is part of $r_g$, which the observer re-estimates continuously. The heat of a short itself is not used: inside a cell it is invisible to the NTCs, and the can over it warms by tenths of a kelvin (Table~\ref{tab:missed}). The thermal signature is the strongest one a short produces, and it is used by the second stage outlined in Section~\ref{sec:future}, an impedance scan that acts as a thermometer for each cell.

\subsection{Physics-based observer}

For each group $g$, the deviation of its voltage from the module median, $\Delta v_g$, is modelled as
\begin{equation}
\Delta v_g(t) = r_g\,I_c(t) + c_g(t) + e_g(t),
\label{eq:group}
\end{equation}
where $I_c$ is the module current as a C-rate, $r_g$ the group's resistance deviation from the median group, $c_g$ a slowly varying offset and $e_g$ the residual. With $\boldsymbol{\theta}_g=[r_g, c_g]^\top$ and $\boldsymbol{\varphi}=[I_c, 1]^\top$, recursive least squares with exponential forgetting updates every second
\begin{equation}
\varepsilon_g = \Delta v_g - \boldsymbol{\varphi}^\top\boldsymbol{\theta}_g,\quad
\mathbf{k}_g = \frac{\mathbf{P}_g\boldsymbol{\varphi}}{\lambda+\boldsymbol{\varphi}^\top\mathbf{P}_g\boldsymbol{\varphi}},\quad
\boldsymbol{\theta}_g \leftarrow \boldsymbol{\theta}_g + \mathbf{k}_g\varepsilon_g,\quad
\mathbf{P}_g \leftarrow \frac{\mathbf{P}_g - \mathbf{k}_g\boldsymbol{\varphi}^\top\mathbf{P}_g}{\lambda},
\label{eq:rls}
\end{equation}
with $\lambda = 1-1/\tau$ and $\tau=\SI{900}{\second}$. The forgetting time sets the trade-off: the offset estimate averages the noise over about $2\tau$ samples, which reduces \SI{0.3}{\milli\volt} to below \SI{0.01}{\milli\volt} at steady load, while a change of $c_g$ is followed within minutes. The observer turns the two marks a short leaves into one signal: the onset step and the charge loss both pull $c_g$ down, whereas the resistance spread appears in $r_g$. Under varying current the two terms are well separated. At constant current, $I_c$ and the constant regressor are collinear and the observer cannot tell a resistance change from an offset; detection is then slower (Section~\ref{sec:fail}).

The features passed to the network are listed in Table~\ref{tab:features}. They describe the change of $c_g$ over 5 and 30 minutes, the residual, the load and, as context, how disturbed the module as a whole is. All group features are referenced to the median over the groups, so the network judges each group against the module.

\begin{table}[t]
\centering\small
\caption{Inputs of the two-rate GRU. Group quantities minus their median over the 23 groups; all clipped to $\pm30$ (mV or C).}
\label{tab:features}
\setlength{\tabcolsep}{4pt}
\begin{tabular}{@{}lll@{}}
\toprule
Cell & Input & Purpose \\
\midrule
fast (\SI{1}{\second}) & $c_g(t)-c_g(t-\SI{5}{\minute})$ & onset step, recent drift \\
 & $c_g(t)-c_g(t-\SI{30}{\minute})$ & sustained drift \\
 & residual $e_g$ & fit quality, transients of this group \\
 & $|I_c|$, change of $I_c$ & load state, current steps \\
 & median over groups of $|c_g(t)-c_g(t-\SI{5}{\minute})|$ and of $|e_g|$ & module-wide disturbance \\
 & state of the slow cell (24 values) & long-term context \\
\midrule
slow (\SI{10}{\second}) & \SI{10}{\second} mean of $c_g$: change over 5 and 30 min & drift with $\sqrt{10}$ less noise \\
 & \SI{10}{\second} mean of $e_g$; mean $|I_c|$ & fit quality, load \\
 & median over groups of the 5-min change & module-wide disturbance \\
\bottomrule
\end{tabular}
\end{table}

\subsection{Two-rate GRU}

\begin{figure}[t]
\centering
\begin{tikzpicture}[font=\small, node distance=6mm and 7mm,
 box/.style={draw, rounded corners, align=center, minimum height=10mm, fill=#1}, box/.default=white, ar/.style={-{Latex[length=2mm]}}]
\node[box=blue!6] (s) {23 group voltages\\ module current\\ (\SI{1}{\hertz})};
\node[box=blue!3, right=of s] (m) {minus the\\ module\\ median};
\node[box=green!8, right=of m] (o) {observer per group\\ RLS, Eq.~(\ref{eq:rls})\\ $r_g$, $c_g$, $e_g$};
\node[box=orange!10, above right=2mm and 8mm of o] (g1) {slow cell\\ 24 units, \SI{10}{\second}};
\node[box=orange!10, below right=2mm and 8mm of o] (g2) {fast cell + head\\ 32 units, \SI{1}{\second}};
\node[box=red!8, right=38mm of o] (a) {alarm rule\\ $p_g>0.99$, \SI{60}{\second}\\ $\hat R$, $\hat I_{\mathrm{sc}}$};
\node[box=gray!10, below=5mm of a] (h) {worst-case\\ hotspot (library)};
\draw[ar] (s)--(m); \draw[ar] (m)--(o); \draw[ar] (o)--(g1); \draw[ar] (o)--(g2); \draw[ar] (g1)--node[right, font=\scriptsize]{state} (g2); \draw[ar] (g2)--(a); \draw[ar] (a)--(h);
\end{tikzpicture}
\caption{Detector chain. Referencing to the module median removes what is common to the groups; the observer separates the load-dependent voltage from the slowly varying offset of each group; the two-rate GRU, with weights shared by the groups, estimates the short probability, resistance and leakage; the estimated power is mapped to the worst-case internal temperature through the response library.}
\label{fig:arch}
\end{figure}
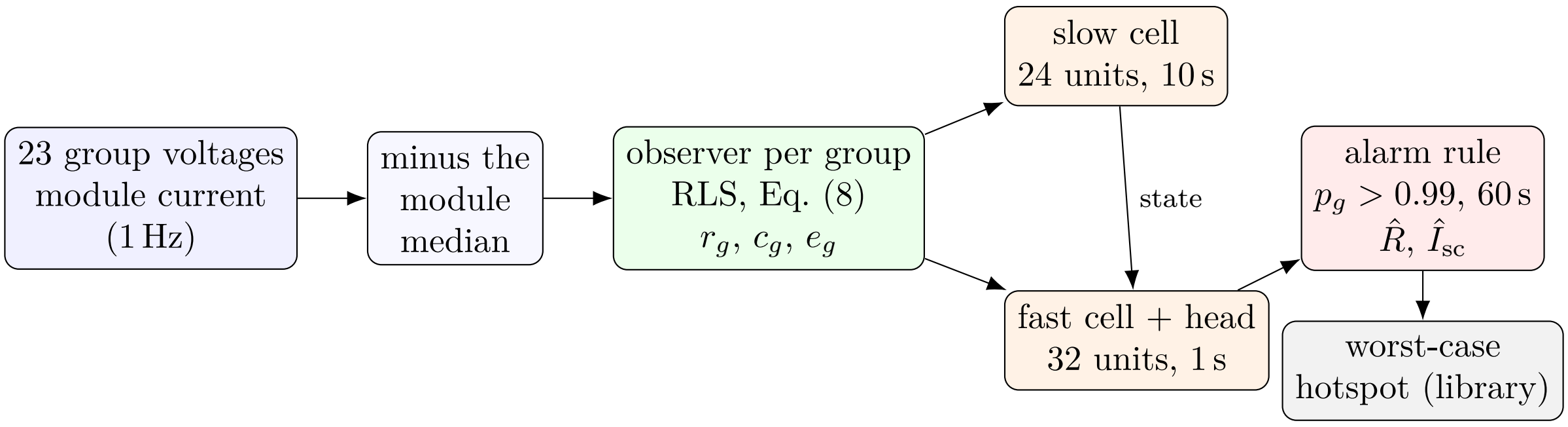

The charge loss of a short becomes visible only over tens of minutes, while the onset step lasts seconds. A single recurrent network at \SI{1}{\hertz} would need a memory of thousands of steps; a network at \SI{0.1}{\hertz} would miss the onset. The detector therefore uses one GRU network with two clocks (Fig.~\ref{fig:arch}). Its slow cell (24 units) steps every \SI{10}{\second} on \SI{10}{\second} means of the observer outputs, $\mathbf{h}^{s}_m=\mathrm{GRU}_s(\mathbf{h}^{s}_{m-1},\mathbf{x}^{s}_m)$: averaging cuts the noise by $\sqrt{10}$, and 180 steps cover 30 minutes. Its fast cell (32 units) steps every second on the 1-Hz features and the last completed state of the slow cell, $\mathbf{h}^{f}_k=\mathrm{GRU}_f\big(\mathbf{h}^{f}_{k-1},[\mathbf{x}^{f}_k,\mathbf{h}^{s}_{m(k)}]\big)$, so it reacts to a step with the long-term trend as context. Each cell follows the standard GRU update
\begin{equation}
\begin{aligned}
\mathbf{z}_k &= \sigma(\mathbf{W}_z\mathbf{x}_k+\mathbf{U}_z\mathbf{h}_{k-1}+\mathbf{b}_z),\quad
\mathbf{r}_k = \sigma(\mathbf{W}_r\mathbf{x}_k+\mathbf{U}_r\mathbf{h}_{k-1}+\mathbf{b}_r),\\
\tilde{\mathbf{h}}_k &= \tanh\!\big(\mathbf{W}_h\mathbf{x}_k+\mathbf{r}_k\odot\mathbf{U}_h\mathbf{h}_{k-1}+\mathbf{b}_h\big),\quad
\mathbf{h}_k = \mathbf{z}_k\odot\mathbf{h}_{k-1}+(1-\mathbf{z}_k)\odot\tilde{\mathbf{h}}_k .
\end{aligned}
\end{equation}
A linear head on the fast state gives, every second and for every group, the short probability $p_g$, $\log_{10}\hat R$ and the leakage current $\hat I_{\mathrm{sc}}\ge0$. The weights are shared by the 23 groups, which are processed as a batch. The network has \num{8478} parameters (\num{2235} in the slow cell, \num{6243} in the fast cell and head) and is small enough for the neural processing unit of an automotive microcontroller (Section~\ref{sec:s32k5}).

An alarm is raised for a group when $p_g>0.99$ for 60 consecutive seconds. The threshold and the persistence were chosen on the validation set, from $K\in\{5,15,30,60,120\}$ seconds and thresholds from 0.95 to 0.998, as the rule that finds the most shorts with at most 0.02 false alarms per module-hour. The alarm latches. After an alarm, the estimated short power $P=U^2/\hat R$ is combined with the response library to give the worst-case temperature rise inside the cell, an upper bound because the position of the short is not known.

\subsection{What the network recognises}

\begin{figure}[t]
\centering
\includegraphics[width=\textwidth]{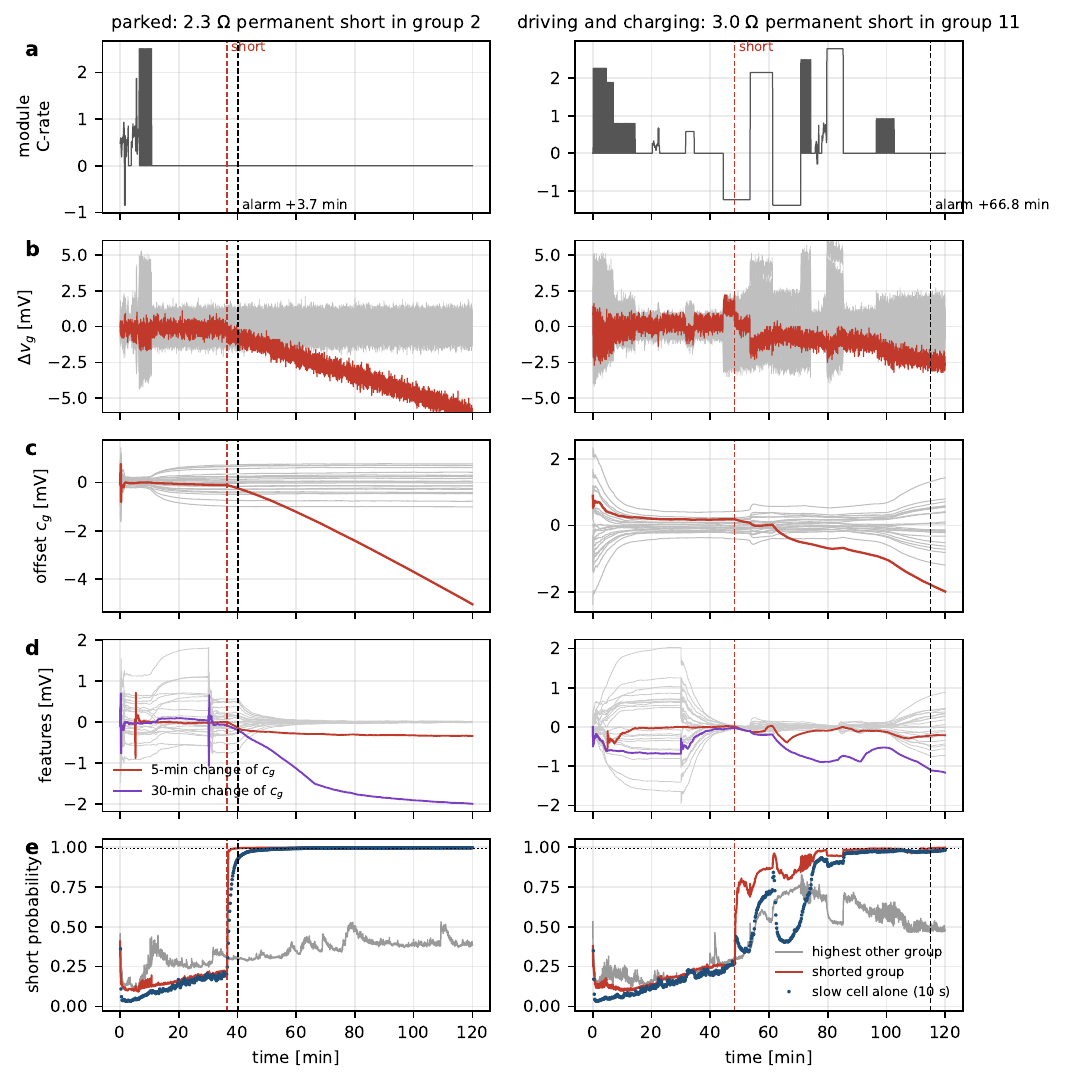}
\caption{Two test scenarios through the detector chain. Left: parked module, \SI{2.3}{\ohm} permanent short in group 2. Right: mixed driving and charging, \SI{3.0}{\ohm} short in group 11. (a) Module current. (b) Group voltages minus the module median as measured (grey: other groups; red: the shorted group). (c) Observer offset $c_g$. (d) The 5- and 30-minute changes of $c_g$ fed to the network (grey: 30-minute change of the other groups). (e) Short probability of the shorted group (red), of the slow cell's own head (blue, every \SI{10}{\second}), and the highest probability among the other groups (grey); dotted: threshold 0.99. Dashed lines: onset of the short and alarm.}
\label{fig:mech}
\end{figure}

Fig.~\ref{fig:mech} follows two test scenarios through the chain. In a parked module (left), a \SI{2.3}{\ohm} short in group 2 lowers the group voltage by only \SI{0.4}{\milli\volt} at onset, within the noise of the raw signal (b). The observer offset of that group leaves the band of the others within minutes and keeps falling, \SI{1.5}{\milli\volt} in 30 minutes (c); its 5- and 30-minute changes stand out (d), and the probability of the group first passes 0.99 \SI{1.9}{\minute} after onset; the alarm follows when it has stayed above the threshold for 60 seconds, \SI{3.7}{\minute} after onset (e). Under mixed driving and charging (right), the voltages of all groups spread by \SI{1.2}{\milli\volt} rms with the current (b). The observer removes most of this spread, but not all of it after large current steps (c). The \SI{3.0}{\ohm} short in group 11 drains \SI{0.8}{\milli\volt} of offset in 30 minutes, and the probability of the group rises to 0.8--0.9 within 15 minutes but first exceeds 0.99 after \SI{45}{\minute}, while the highest probability among the other groups reaches up to 0.83 after the load changes; the alarm comes after \SI{67}{\minute}. This is the case that limits the detection at \SIrange{3}{10}{\ohm}: under load, the short has to drain about as much charge as the residual spread the observer leaves. The slow cell on its own (blue dots) rises more slowly and more steadily than the head on the fast state.

The network has learned which changes of $c_g$ are not shorts. A load step moves all groups in proportion to their resistance and is removed by the observer; what remains is a short transient in $e_g$ and in the module-wide medians, which the network has seen in training without a short. A temperature change alters $r_g$ and briefly $c_g$, but recovers. Noise has no persistence. A short is the only cause in the training data that gives a step followed by a fall of $c_g$ that never recovers, at a rate consistent with the estimated leakage, which is what the physics term of the loss enforces (Section~\ref{sec:train}). Without the observer, with raw voltages as input, the same network architecture found only 26\% of the \SIrange{0.3}{1}{\ohm} shorts.

\subsection{Training}
\label{sec:train}

The loss combines data terms and a physics term,
\begin{equation}
\mathcal{L} = \mathcal{L}_{\mathrm{BCE}} + 0.3\,\mathcal{L}_{\log R} + 0.1\,\mathcal{L}_{I_{\mathrm{sc}}} + 0.05\,\mathcal{L}_{\mathrm{phys}} + 0.3\,\mathcal{L}_{\mathrm{BCE}}^{s},
\end{equation}
where $\mathcal{L}_{\mathrm{BCE}}$ is the binary cross-entropy of $p_g$, weighted five times on positive samples; $\mathcal{L}_{\log R}$ a Huber loss on $\log_{10}\hat R$ for the shorted group after onset; $\mathcal{L}_{I_{\mathrm{sc}}}$ a log-scaled error of the leakage current; and $\mathcal{L}_{\mathrm{BCE}}^{s}$ the cross-entropy of an auxiliary head on the slow cell, on \SI{10}{\second} labels, which keeps the slow state a short detector in its own right. The physics term asks the predicted leakage and its integral, the charge lost, to explain the deviation of the group voltage: for each sequence, $\Delta v_g$ is fitted by $-a\hat I_{\mathrm{sc}} - b\hat Q + c\,I_c + d$, with $\hat Q=\int\hat I_{\mathrm{sc}}\,\mathrm{d}t$, and $\mathcal{L}_{\mathrm{phys}}$ is the residual of this fit relative to the fit without the leakage terms. The two cells were first trained separately as single-rate detectors (2000 steps each), then joined and trained together on one-hour windows starting at a \SI{10}{\second} boundary (1200 steps, 32 scenarios with the shorted group and three others per step), with Adam, a cosine-decay learning rate from \num{1.5e-3} and gradient clipping, in JAX. The weights that connect the slow state to the fast cell start at zero, so the joint training starts from the single-rate fast detector.

\section{Results}
\label{sec:results}

All results in this section are for soft shorts in a simulated 23s9p module, where the detector finds permanent shorts up to about \SI{10}{\ohm} within two hours, the limit expected from Eq.~(\ref{eq:floor}); only Section~\ref{sec:exp} uses measurements, on one cell.

\subsection{Module twin}

\begin{figure}[t]
\centering
\includegraphics[width=\textwidth]{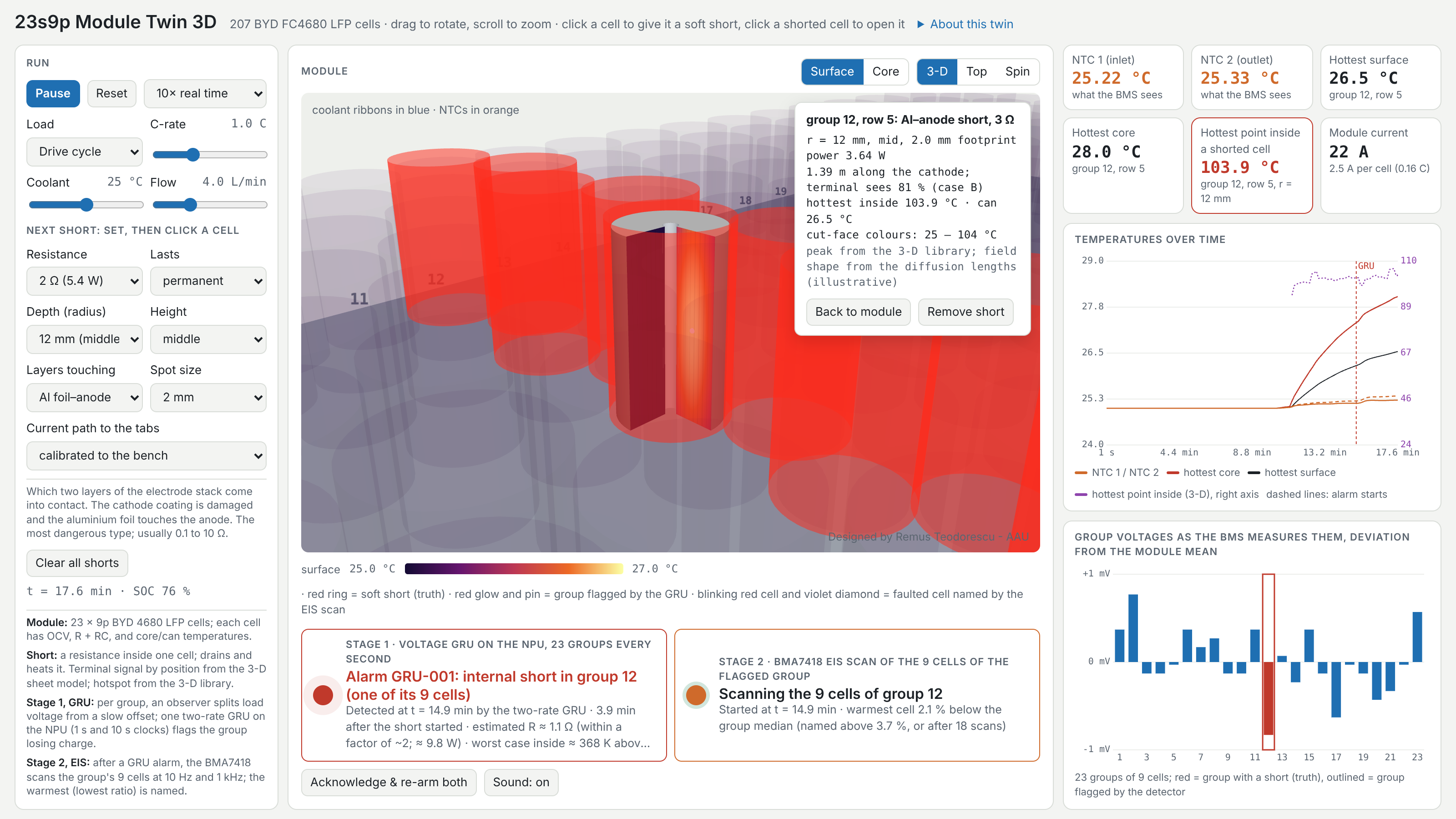}
\caption{Three-dimensional twin of the 23s9p module with a permanent \SI{3}{\ohm} short in group 12 (drive cycle, $\times600$ real time). Centre: module with the shorted cell opened. Right: NTC readings, hottest surface, core and internal hotspot, temperature history and group-voltage deviations as the BMS measures them. Bottom: stage-1 alarm. The stage-2 panel (cell-level impedance scan) belongs to future work and is not evaluated here.}
\label{fig:twin}
\end{figure}

Fig.~\ref{fig:twin} shows the interactive three-dimensional module twin that runs the module simulator, the response library and the trained detector in a web browser; the JavaScript and Python implementations of the detector agree to \num{2e-5} in probability. In the example, a permanent \SI{3}{\ohm} Al--anode short (\SI{2}{\milli\metre}, $r=\SI{12}{\milli\metre}$, mid-height) is placed in a cell of group 12 under a drive cycle. At a coolant temperature of \SI{25}{\celsius}, the two NTCs read \SI{25.2}{} and \SI{25.3}{\celsius} and the hottest can surface in the module, on the shorted cell, \SI{26.5}{\celsius}, while the hottest point inside that cell reaches about \SI{103}{\celsius}. The detector flags group 12 \SI{3.9}{\minute} after onset, with an estimated resistance of \SI{1.1}{\ohm}.

\subsection{Detection performance}

\begin{figure}[t]
\centering
\includegraphics[width=\textwidth]{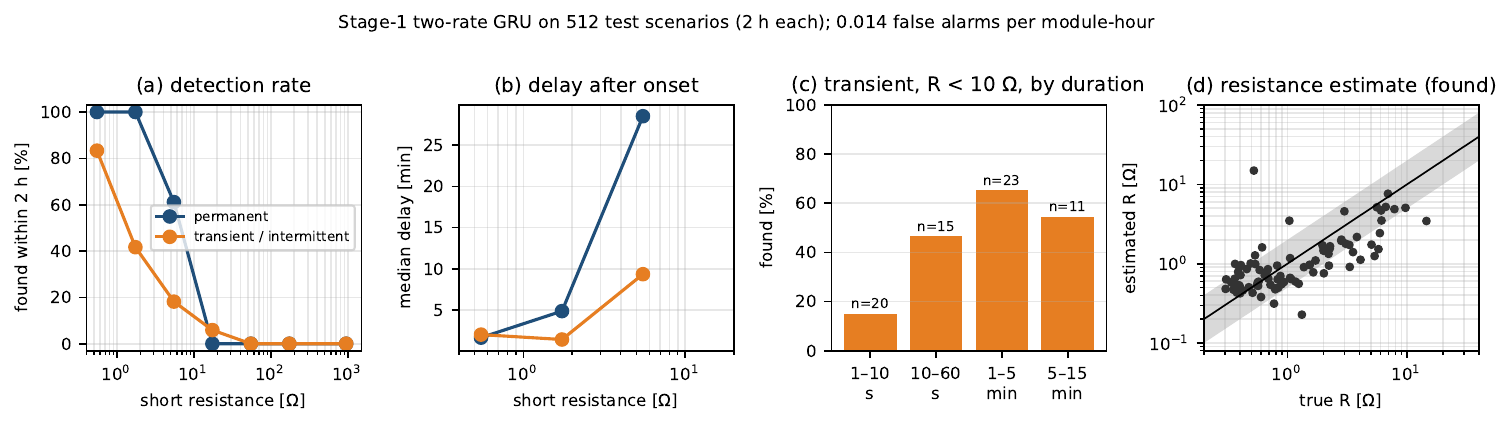}
\caption{Stage-1 detection on the test set. (a) Share of shorts found within the two-hour scenario and (b) median delay after onset, against short resistance. (c) Transient and intermittent shorts below \SI{10}{\ohm}, by duration. (d) Estimated against true resistance for the detected shorts; band: factor of 2.}
\label{fig:det}
\end{figure}

Table~\ref{tab:det} and Fig.~\ref{fig:det} give the results on the 512 test scenarios, which the network and the alarm rule did not see. Of the 318 scenarios with a short, permanent shorts below \SI{1}{\ohm} were all found, with a median delay of \SI{1.6}{\minute}; \SIrange{1}{3}{\ohm}, also all (\SI{4.8}{\minute}); \SIrange{3}{10}{\ohm}, 61\% (\SI{29}{\minute}). No permanent short above \SI{10}{\ohm} was found within two hours. The false-alarm rate is 0.014 per module-hour, one in about 73 module-hours. For detected shorts, the median error of the estimated resistance is a factor of 1.6, and 73\% of the estimates are within a factor of 2 (Fig.~\ref{fig:det}d). The results are those of the streaming implementation that also runs in the browser twin; the firmware uses the same observer and features in float32 and the GRU in int8 (Section~\ref{sec:s32k5}).

\begin{table}[t]
\centering
\caption{Stage-1 detection on the test set (512 two-hour scenarios). Delay: median after onset, detected cases.}
\label{tab:det}
\begin{tabular}{lrrrrrr}
\toprule
 & \multicolumn{3}{c}{Permanent} & \multicolumn{3}{c}{Transient / intermittent} \\
\cmidrule(lr){2-4}\cmidrule(lr){5-7}
$R_{\mathrm{sc}}$ (\si{\ohm}) & $n$ & Found & Delay & $n$ & Found & Delay \\
\midrule
0.3--1 & 27 & 100\% & \SI{1.6}{\minute} & 24 & 83\% & \SI{2.0}{\minute} \\
1--3 & 18 & 100\% & \SI{4.8}{\minute} & 12 & 42\% & \SI{1.4}{\minute} \\
3--10 & 18 & 61\% & \SI{29}{\minute} & 33 & 18\% & \SI{9.3}{\minute} \\
10--30 & 22 & 0\% & -- & 17 & 6\% & \SI{29}{\minute} \\
30--3000 & 71 & 0\% & -- & 76 & 0\% & -- \\
\midrule
\multicolumn{7}{l}{False alarms: 0.014 per module-hour.} \\
\bottomrule
\end{tabular}
\end{table}

\subsection{Where detection fails}
\label{sec:fail}

The failures fall into three groups.

\paragraph{Shorts above about \SI{10}{\ohm}.} The boundary agrees with Eq.~(\ref{eq:floor}): above \SI{10}{\ohm} the two-hour drift is below about \SI{0.3}{\milli\volt}, at the level of the measurement noise and of the residual group-to-group differences left by the observer. These shorts are not harmless. Table~\ref{tab:missed} combines the short power with the response library: a \SI{10}{\ohm} short with a \SI{0.5}{\milli\metre} footprint keeps a spot about \SI{50}{\kelvin} above its surroundings, while the can over it warms by a few tenths of a kelvin. A \SI{30}{\ohm} short gives \SIrange{6}{22}{\kelvin} locally. Undetected, such shorts remain in the cell over days and weeks, which is the accumulation described in Section~\ref{sec:intro}.

\begin{table}[t]
\centering
\caption{Short power at \SI{3.3}{\volt} and steady local temperature rise for three footprints (refined patch, mid-radius), against detection within two hours (permanent shorts).}
\label{tab:missed}
\begin{tabular}{rrrrrrl}
\toprule
$R_{\mathrm{sc}}$ & $P_{\mathrm{sc}}$ & \multicolumn{3}{c}{Local rise (\si{\kelvin})} & Can side & Found \\
\cmidrule(lr){3-5}
(\si{\ohm}) & (\si{\watt}) & \SI{0.25}{\milli\metre} & \SI{1}{\milli\metre} & \SI{4}{\milli\metre} & (\si{\kelvin}) & in \SI{2}{\hour} \\
\midrule
3 & 3.6 & 220 & 130 & 57 & 12 & 61--100\% \\
10 & 1.1 & 67 & 40 & 17 & 3.6 & 0--61\% \\
30 & 0.36 & 22 & 13 & 5.7 & 1.2 & 0\% \\
100 & 0.11 & 6.7 & 4.0 & 1.7 & 0.36 & 0\% \\
\bottomrule
\multicolumn{7}{l}{\footnotesize Rises above \SI{100}{\kelvin} are outside the validity of the linear thermal model (separator melting).}
\end{tabular}
\end{table}

\paragraph{Short transient shorts.} Transient shorts below \SI{10}{\ohm} lasting \SIrange{1}{10}{\second} were found in 15\% of cases, against 47--65\% for those lasting longer (Fig.~\ref{fig:det}c). A transient short leaves only a step of a few millivolts or less for a few samples and a charge loss of $U\,t_{\mathrm{sc}}/R$, a few millicoulombs to coulombs, far below the drift the slow cell can see. The patch study shows that even a \SI{1}{\second} event can heat a millimetre spot by tens of kelvin. At \SI{1}{\hertz} group sampling this class is, in practice, invisible; recurrence of such events would show only after many repetitions.

\paragraph{Delay and false alarms.} Delays of \SIrange{5}{30}{\minute} at \SIrange{1}{10}{\ohm} follow from the charge needed to exceed the noise and the residual spread under load (Fig.~\ref{fig:mech}, right). Shorter delays would require lower noise or a higher signal per short, not a larger network. The false-alarm rate of 0.014 per module-hour, set on validation data, is too high for a vehicle fleet; the threshold trades directly against the detection boundary. The rate is that of two-hour scenarios; continuous operation over many hours is not covered here.

\subsection{Sensitivity to cell-monitor errors}
\label{sec:noise}

All detection takes place within a few millivolts, so the result depends on how well the cell monitor measures. The network was trained with \SI{0.3}{\milli\volt} rms white noise and \SI{0.1}{\milli\volt} resolution per group. Table~\ref{tab:noise} gives the test results of the same network, not retrained, when errors it has not seen are added to every group channel and the voltages are referenced to the module median again. Errors common to all channels, such as the drift of a shared voltage reference, cancel exactly in the referencing and are not listed.

\begin{table}[t]
\centering\small
\caption{Permanent shorts found within two hours (median delay) and false alarms, for added cell-monitor errors; float detector, not retrained, same 512 test scenarios. Drift: a sinusoidal offset of each channel, period 0.5--4~h, random phase. FA: false alarms.}
\label{tab:noise}
\begin{tabular}{@{}lcccc@{}}
\toprule
Channel error & \SIrange{0.3}{1}{\ohm} & \SIrange{1}{3}{\ohm} & \SIrange{3}{10}{\ohm} & FA/module-h \\
\midrule
\SI{0.3}{\milli\volt} white (training) & 100\% (\SI{1.6}{\minute}) & 100\% (\SI{4.8}{\minute}) & 61\% (\SI{29}{\minute}) & 0.014 \\
\SI{0.6}{\milli\volt} white & 100\% (\SI{2.0}{\minute}) & 94\% (\SI{15}{\minute}) & 22\% (\SI{20}{\minute}) & 0.001 \\
\SI{1.0}{\milli\volt} white & 100\% (\SI{7.2}{\minute}) & 78\% (\SI{27}{\minute}) & 11\% & 0.000 \\
\SI{0.1}{\milli\volt} drift & 100\% (\SI{1.6}{\minute}) & 100\% (\SI{7.3}{\minute}) & 56\% (\SI{30}{\minute}) & 0.013 \\
\SI{0.3}{\milli\volt} drift & 100\% (\SI{1.7}{\minute}) & 89\% (\SI{11}{\minute}) & 17\% (\SI{20}{\minute}) & 0.016 \\
\bottomrule
\end{tabular}
\end{table}

Shorts below \SI{1}{\ohm} are found at every error level tested. With more white noise the network becomes more cautious: it raises fewer false alarms but finds fewer of the weaker shorts, because the drift of a \SIrange{3}{10}{\ohm} short then lies within the spread of the noisy offsets. A slow channel drift of \SI{0.1}{\milli\volt} has little effect; \SI{0.3}{\milli\volt} affects shorts above about \SI{2}{\ohm}, whose two-hour drift is of the same size, without raising the false-alarm rate. For a real system, five measures follow from this:
\begin{enumerate}
\item measure the noise and drift of the cell monitor and its channel offsets against its die temperature, and train the network at that level; the module twin takes the noise model as a parameter;
\item sample all group voltages and the current synchronously, so that load steps do not appear as group differences;
\item give the observer the known inputs: balancing currents and, through the NTCs and a coolant model, the temperature of each group for the small entropic change of the OCV;
\item use rest periods, where the drift of Eq.~(\ref{eq:floor}) is cleanest, with longer observation windows;
\item confirm a flagged group with a physically independent signal, the cell impedance (Section~\ref{sec:future}).
\end{enumerate}

\subsection{Implementation on an automotive microcontroller}
\label{sec:s32k5}

\begin{figure}[t]
\centering
\includegraphics[width=\textwidth]{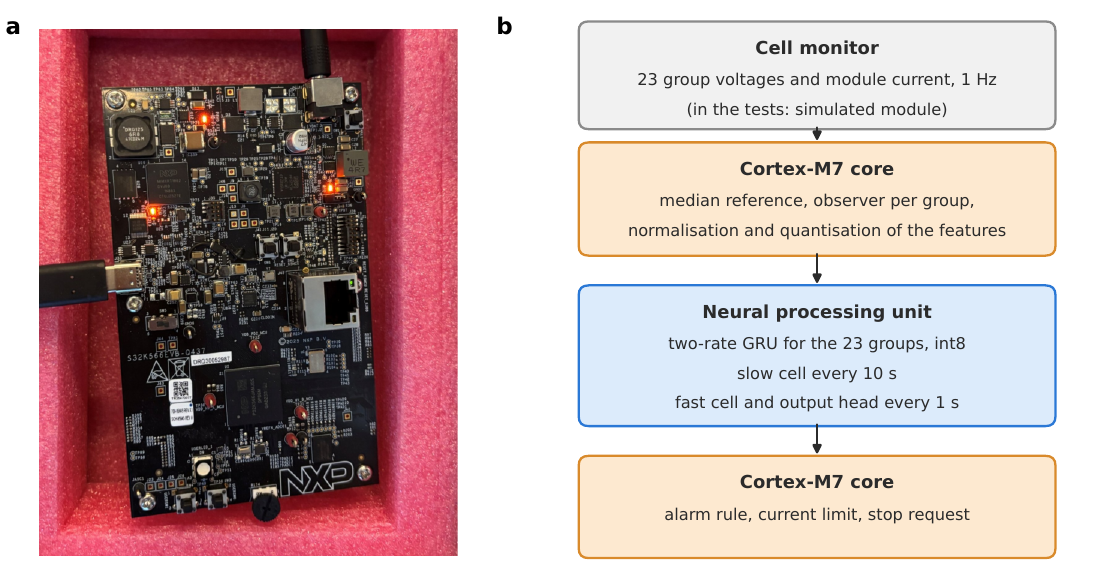}
\caption{Implementation on the S32K566. (a) Evaluation board in the test set-up. (b) Partition of the detector: observer, quantisation of the features, alarm rule and control on a Cortex-M7 core, the two-rate GRU on the NPU.}
\label{fig:platform}
\end{figure}

\paragraph{Platform.} The target is the NXP S32K566, a member of the S32K5 family of automotive microcontrollers \cite{NXP2025S32K5,Zephyr2025S32K5}, which combines Arm Cortex-M7 and Cortex-R52 cores with a neural processing unit (NPU) and embedded non-volatile memory. The work used the S32K566 evaluation board (Fig.~\ref{fig:platform}a). The detector uses one Cortex-M7 core (M7), clocked at \SI{800}{\mega\hertz}, and the NPU; the other cores, which an integrated zonal or BMS controller would use for its other functions, are left free. Fig.~\ref{fig:platform}b shows the partition. The M7 runs the observer, normalises and quantises the features, and runs the alarm rule and the control: a current limit of C/2 after an alarm, and a stop request when the estimated short power exceeds \SI{4}{\watt} or the worst-case internal rise from the response library exceeds \SI{60}{\kelvin}. The two-rate GRU for the 23 groups runs in int8 arithmetic as two graphs of batch 23, the slow cell every \SI{10}{\second} and the fast cell with the head every second; the hidden states are inputs and outputs of the graphs, so that no state is kept between calls. The network was deployed with the eIQ Auto tool chain of the manufacturer, which converts the trained model to int8 graphs and executes them on the NPU, with a small part of the operators on the M7. The firmware was ported to the board by one of the authors (M.B.B.). The graphs on the NPU agree with the same int8 graphs run on a PC within 10~LSB in the hidden state and 2~LSB in the outputs. A control build runs the GRU on the M7 alone, in the int8 code of the firmware.

\paragraph{Effect of int8 quantisation.} Two int8 versions of the GRU were compared with the float detector on the 512 test scenarios, on a PC. The first is the int8 code of the firmware, which the control build runs on the M7: it has one scale per feature, and its tensor ranges were set on validation scenarios (input features at the 99.9th percentile). The second are the int8 graphs as the tool chain quantises them for the NPU, with one scale per tensor, executed on the PC in the same detector loop; the execution on the NPU, which differs from these graphs by up to 10~LSB, is not part of this comparison. The alarm rule was chosen again for the int8 code in the same way as for the float detector, $p>0.98$ for \SI{120}{\second}, and is used for both. Both versions found all permanent shorts below \SI{3}{\ohm}, as the float detector did. At \SIrange{3}{10}{\ohm} the first found 7 of 18 (39\%) and the second 11 of 18 (61\%, as the float detector); the eIQ int8 graphs also found 2 of the 22 permanent shorts of \SIrange{10}{30}{\ohm}, where the float detector and the first version found none. The false-alarm rates were 0.021 and 0.018 per module-hour against 0.014 in float (22, 18 and 14 alarms in the 1024 module-hours of these two-hour scenarios). Quantisation therefore changes single outcomes at the detection boundary, in a direction that depends on the quantisation scheme, and raises the false-alarm rate, which quantisation-aware training may reduce. These statistics were computed on the PC; they have not been repeated on the board.

\begin{figure}[t]
\centering
\includegraphics[width=\textwidth]{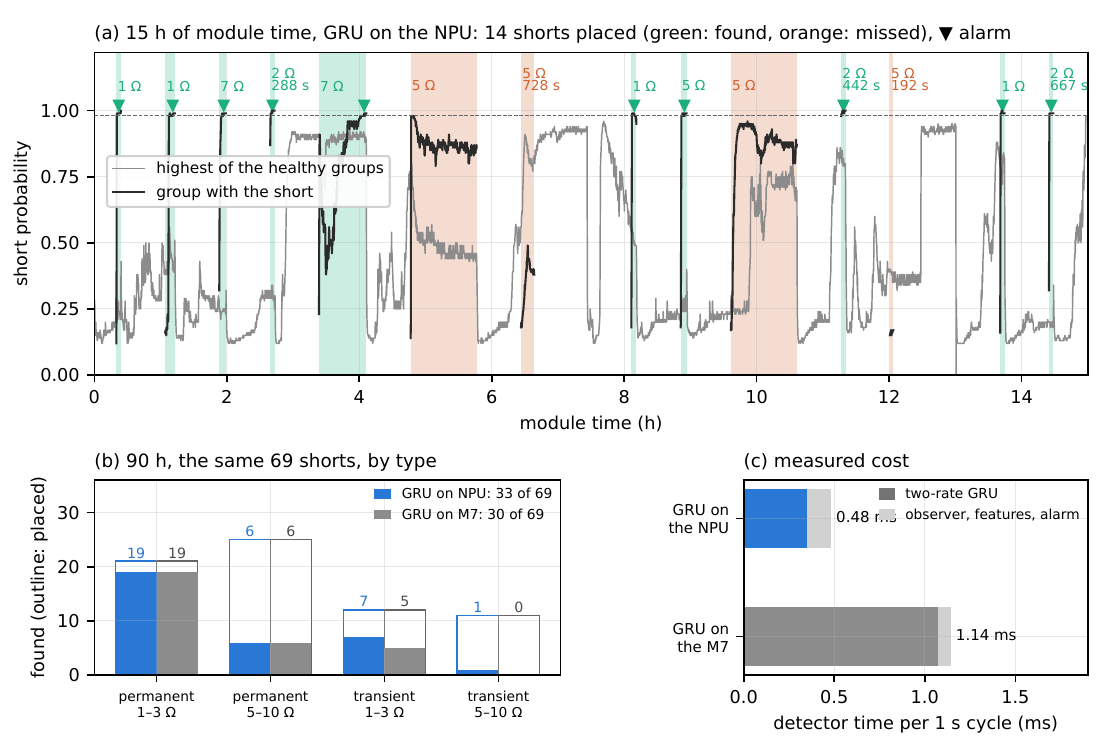}
\caption{Detector on the S32K566 evaluation board, with the module twin as the plant. (a) A run of \SI{15}{\hour} of module time with the GRU on the NPU, on the first part of the sequence: short probability of the group with the short and the highest probability of the other 22 groups, from the console of the board; labels give the resistance and, for transient shorts, the duration; dashed line: alarm threshold. (b) The 69 shorts of the first \SI{90}{\hour}: placed (outline) and found in the right group, for the two builds. (c) Measured time of the detector per cycle.}
\label{fig:board}
\end{figure}

\paragraph{Tests on the board.} In the tests the cells and the cell monitor are replaced by the module twin of Section~\ref{sec:short} with short injection, computed on the same microcontroller at 30 times real time; its computing time is not part of the detector times given below. Each short is removed \SI{2}{\minute} after its alarm, or after one hour without one and is then counted as missed; the detector is re-armed, the shorted cell is brought back to the charge of its group, and the next short follows \SI{40}{\minute} later. The build with the GRU on the NPU and the control build were run on the same random sequence of loads and of shorts of \SIrange{1}{10}{\ohm}, permanent and transient. The first \SI{90}{\hour} of module time, with the same 69 shorts in both runs, are compared (Table~\ref{tab:board}, Fig.~\ref{fig:board}).

The NPU build found 33 of the 69 shorts in the right group and the control build 30, neither with an alarm in a wrong group. The median delays were 135 and \SI{138}{\second}, of which \SI{120}{\second} is the alarm rule; single delays reached \SI{55}{\minute}, also at \SI{1}{\ohm}. Both builds found 19 of the 21 permanent shorts of \SIrange{1}{3}{\ohm} and 6 of the 25 permanent shorts of \SIrange{5}{10}{\ohm} within the hour allowed, and 8 and 5 of the 23 transient shorts (\SIrange{178}{861}{\second}). The outcome differs for 13 of the 69 shorts: 8 were found only by the NPU build and 5 only by the control build. Eleven of the 13 are shorts of \SIrange{5}{10}{\ohm} or transient; the other two are a permanent \SI{3}{\ohm} short found only by the control build and a permanent \SI{1}{\ohm} short that the NPU build found after \SI{55}{\minute} and the control build missed. The conditions of the two runs are not the same, however: each short follows the removal of the previous one, so the same short comes at a different time in the two runs (median \SI{1.7}{\hour} apart) and at a different state of charge. By Eq.~(\ref{eq:floor}) the drift caused by a short is smallest on the plateau of the open-circuit voltage. Of the permanent shorts of \SIrange{5}{10}{\ohm}, none of the 25 placed between 40\% and 70\% state of charge was found, in either run, against 12 of the 25 placed outside this range, and in all eight such shorts with a different outcome the build that found the short had it outside this range. The state of charge at which a short is placed therefore explains most of the differences; the effect of the int8 version alone is seen on the test set and in the five cases below, where the conditions are the same. The NPU build raised one alarm without a short, in a group from which a \SI{1}{\ohm} short had been removed \SI{23}{\minute} earlier; that short, the 70th of this run and not among the 69 compared, had been found only after \SI{51}{\minute}. The two builds therefore detect about equally well. On the test set the two int8 versions found all permanent shorts of \SIrange{1}{3}{\ohm} and 39\% and 61\% of those of \SIrange{3}{10}{\ohm} within two hours; the board runs, which allow one hour, give 90\% at \SIrange{1}{3}{\ohm} and 24\% at \SIrange{5}{10}{\ohm}.

\begin{table}[t]
\centering
\caption{Detector on the S32K566 evaluation board with the module twin as the plant: build with the GRU on the NPU and control build with the GRU in int8 on the M7, same sequence of loads and shorts. The detector is re-armed after each short. Times per \SI{1}{\second} cycle, mean over the run, without the module twin.}
\label{tab:board}
\small\setlength{\tabcolsep}{6pt}
\begin{tabular}{@{}lrr@{}}
\toprule
 & GRU on the NPU & GRU on the M7 \\
\midrule
\multicolumn{3}{@{}l}{\textit{First \SI{90}{\hour} of module time, the same 69 shorts of \SIrange{1}{10}{\ohm}}} \\
Found in the right group & 33 & 30 \\
Alarms in wrong groups & 0 & 0 \\
Missed (no alarm within one hour) & 36 & 39 \\
Alarms without a short$^{a}$ & 1 & 0 \\
Median delay (s) & 135 & 138 \\
Permanent, \SIrange{1}{3}{\ohm}: found of 21 & 19 & 19 \\
Permanent, \SIrange{5}{10}{\ohm}: found of 25 & 6 & 6 \\
Transient, \SIrange{1}{3}{\ohm}: found of 12 & 7 & 5 \\
Transient, \SIrange{5}{10}{\ohm}: found of 11 & 1 & 0 \\
\midrule
\multicolumn{3}{@{}l}{\textit{Cost}} \\
Detector time per cycle (\si{\milli\second}) & 0.48 & 1.14 \\
\quad of which two-rate GRU (\si{\milli\second}) & 0.35 & 1.07 \\
Worst cycle (\si{\milli\second}) & 1.00 & 1.69 \\
RAM of the detector (\si{\kilo\byte}) & 206 & 206 \\
Graphs and code in non-volatile memory (\si{\kilo\byte}) & 80 & 35 \\
\bottomrule
\end{tabular}

\smallskip{\footnotesize $^{a}$ In the first \SI{90}{\hour}; the alarm followed the 70th short of this run, which is not among the 69 compared.}
\end{table}

\paragraph{Comparison with the PC.} Five cases were run with the int8 code of the firmware on a PC and with both builds on the board: \SI{3}{\ohm} during a drive cycle, \SI{1}{\ohm} during a C/3 charge and \SI{1}{\ohm} for \SI{60}{\second} (one hour each), and \SI{10}{\ohm} in a parked module and a drive without a short (two hours each). The control build raised each alarm in the same second and in the same group as the PC, and none in the case without a short. The NPU build was within \SI{2}{\second} in the first three cases and raised no alarm without a short, but it did not find the \SI{10}{\ohm} short in the parked module: the probability of the group reached 0.98 and then fell, so the rule ($p>0.98$ for \SI{120}{\second}) was not met, where the PC and the control build raised the alarm \SI{362}{\second} after the short. This case, too, lies at the decision threshold.

\paragraph{Time and memory.} With the GRU on the NPU the detector takes \SI{0.48}{\milli\second} per second, 0.05\% of the cycle, and \SI{1.00}{\milli\second} in the worst cycle; with the GRU on the M7 it takes \SI{1.14}{\milli\second}, 2.4 times more (Table~\ref{tab:board}, Fig.~\ref{fig:board}c). The GRU itself takes \SI{0.35}{\milli\second} with the NPU against \SI{1.07}{\milli\second} on the M7. The detector needs \SI{206}{\kilo\byte} of RAM, of which \SI{184}{\kilo\byte} is the observer with its 30-minute offset history, and \SI{80}{\kilo\byte} of non-volatile memory for the graphs and its code (\SI{35}{\kilo\byte} in the control build).

\FloatBarrier

\subsection{Experimental validation}
\label{sec:exp}

\begin{figure}[t]
\centering
\includegraphics[width=\textwidth]{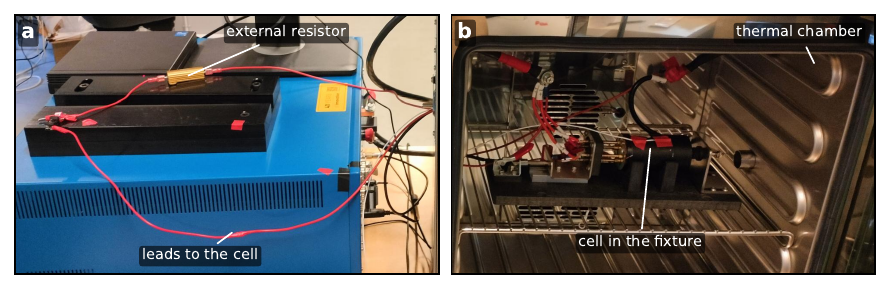}
\caption{Set-up of the external-resistor tests. (a) Power resistor outside the thermal chamber, connected to the cell by leads. (b) Cell in its fixture in the thermal chamber.}
\label{fig:setup}
\end{figure}

\paragraph{Tests.} The electrical signature of a short was measured on a cell with external resistors, in three tests at \SI{25}{\celsius} on cell c4, of the same type as the cell of \cite{Teodorescu2026P1}. In the first, the cell was brought to 50\% SOC by a 1C discharge from full and rested for two hours; resistors of nominally 10, 3 and \SI{1}{\ohm} were then switched across its terminals for \SI{30}{\minute} each, with at least one hour of rest between them, and the voltage was recorded every \SI{0.1}{\second}. In the second, after the same discharge and \SI{74}{\minute} of rest, resistors of 30 and \SI{100}{\ohm} were closed for two hours each, with one hour of rest between them (\SI{1}{\second} sampling). In the third, the cell was charged to full, rested, and run three times in a row through the dynamic profile of \cite{Teodorescu2026MTTDFN}: \SI{90}{\minute} with currents up to \SI{30}{\ampere} (2C) in both directions and \SI{11.4}{\ampere\hour} of net discharge. A resistor of \SI{3}{\ohm}, and in a second run of \SI{10}{\ohm}, was closed \SI{30}{\minute} into the profile and opened one minute before its end; a run without resistor is the reference. The resistors were outside the thermal chamber and were switched by hand (Fig.~\ref{fig:setup}); their values are nominal and the resistance of the leads was not measured, so the current through the resistor is taken as the cell voltage over the nominal value. The heat of the resistor is outside the cell, so the tests address the electrical signature only. The noise of the recorded voltage was \SI{0.12}{\milli\volt} rms at \SI{10}{\hertz} and \SI{0.04}{\milli\volt} for \SI{1}{\second} means in the first test, well below the \SI{0.3}{\milli\volt} assumed for the cell monitor.

\begin{figure}[t]
\centering
\includegraphics[width=\textwidth]{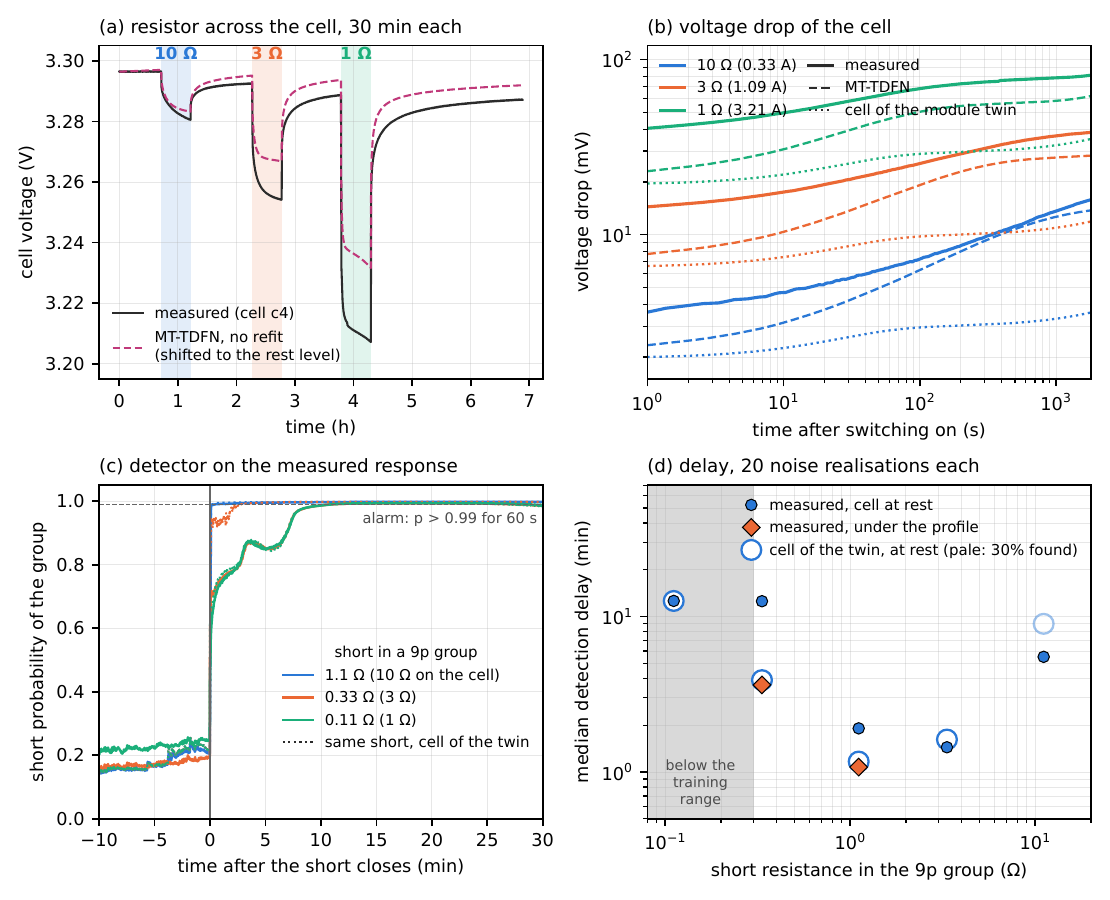}
\caption{External-resistor test on cell c4 at rest, first test. (a) Cell voltage, measured and from the MT-TDFN model without refit. (b) Voltage drop after closing: measured, MT-TDFN and the equivalent-circuit cell of the module twin. (c) Short probability of the group when the measured response is given to the detector as one group of a parked module, with the cell-monitor noise of the twin; dotted: the same short with the cell of the twin. (d) Median detection delay against the equivalent short resistance for all measured cases of the three tests; open symbols: cell of the twin.}
\label{fig:exp}
\end{figure}

\paragraph{Signature at rest.} Each resistor produced a step at closing, a further fall while it was closed, and a slow recovery after opening (Fig.~\ref{fig:exp}a). In the first test the step corresponds to \SIrange{11}{13}{\milli\ohm} after \SI{1}{\second}; the fall continued to \SI{16}{\milli\volt} at \SI{10}{\ohm} (\SI{0.33}{\ampere}), \SI{38}{\milli\volt} at \SI{3}{\ohm} and \SI{82}{\milli\volt} at \SI{1}{\ohm} after \SI{30}{\minute} (Table~\ref{tab:exp}). The response is not proportional to the current: after \SI{30}{\minute} it is \SI{48}{\milli\ohm} at \SI{0.33}{\ampere} and \SI{25}{\milli\ohm} at \SI{3.2}{\ampere}. The MT-TDFN model, with the parameters of \cite{Teodorescu2026MTTDFN} and no refit, reproduces the growth from \SI{1}{\second} to \SI{30}{\minute} within 5 to 14\% and the recovery; its step is \SI{7}{\milli\ohm}, 4 to \SI{6}{\milli\ohm} below the measured one, a difference of the size of a contact resistance in the fixture or of the spread between cells (Fig.~\ref{fig:exp}b).

\begin{figure}[t]
\centering
\includegraphics[width=\textwidth]{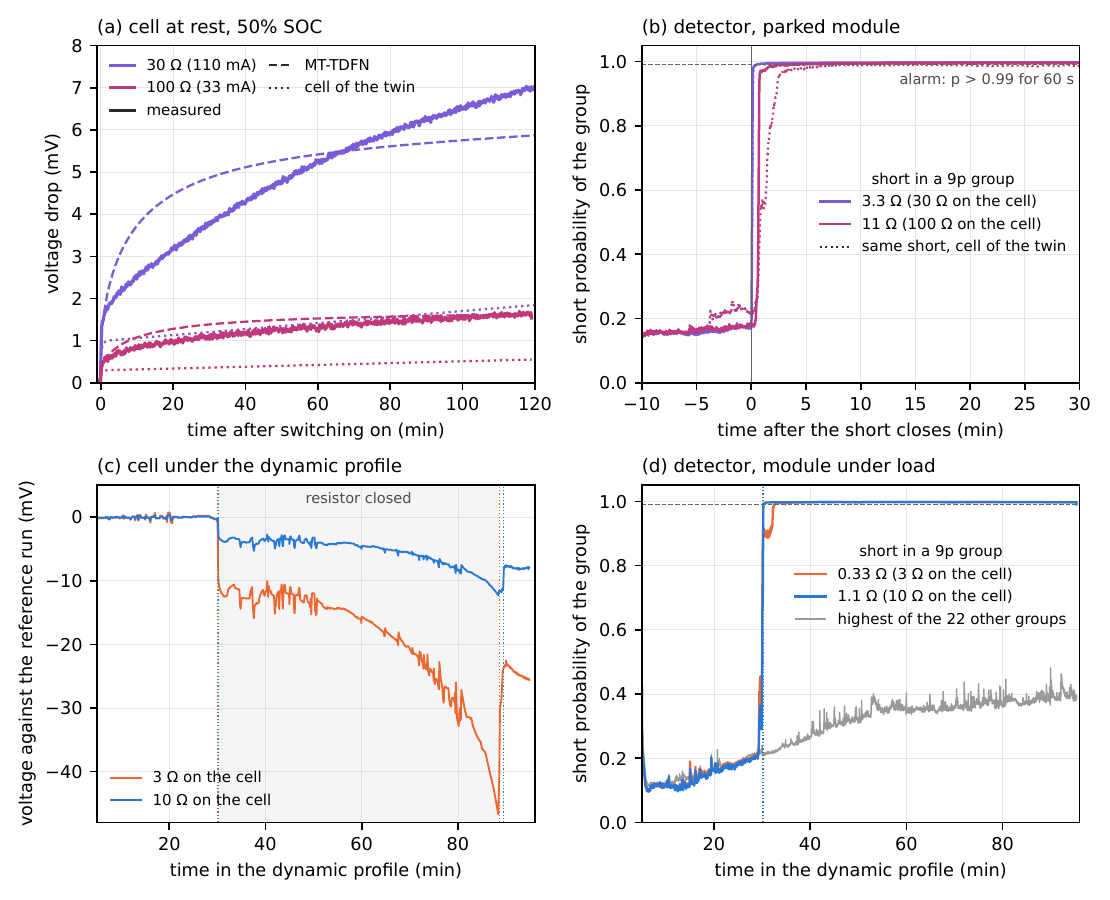}
\caption{External-resistor tests on cell c4, second and third test. (a) Voltage drop at rest with 30 and \SI{100}{\ohm} closed for two hours: measured, MT-TDFN without refit and the cell of the module twin. (b) Short probability of the group when these responses are given to the detector as one group of a parked module; dotted: the same short with the cell of the twin. (c) Cell under the dynamic profile: voltage against the reference run, corrected for the difference of the applied current, with 3 and \SI{10}{\ohm} closed in the shaded interval. (d) Short probability when the two runs are given to the detector as one group of a module under load, with the reference run as the other 22 groups; vertical line: the resistor closes.}
\label{fig:exp2}
\end{figure}

At 30 and \SI{100}{\ohm} (0.11 and \SI{0.033}{\ampere}) the step was 1.1 and about \SI{0.2}{\milli\volt}, and the fall reached 3.8 and \SI{1.1}{\milli\volt} after \SI{30}{\minute} and 7.0 and \SI{1.6}{\milli\volt} after two hours (Fig.~\ref{fig:exp2}a). One hour after the \SI{30}{\ohm} resistor was opened the voltage had recovered by \SI{3.1}{\milli\volt} only: the cell had lost \SI{0.22}{\ampere\hour}, and its rest voltage is not flat at this state of charge. Per ampere, the fall after \SI{30}{\minute} is 34 and \SI{32}{\milli\ohm}, less than the \SI{48}{\milli\ohm} at \SI{10}{\ohm} in the first test. The response therefore does not scale in a simple way with the current; it also depends on the rest before the resistor is closed. The MT-TDFN model without refit is 30\% above these two responses after \SI{30}{\minute} and within 16\% after two hours, but it recovers almost completely after opening, where the cell does not.

In all five cases the equivalent-circuit cell of the module twin, on which the detector was trained, gives a fall after \SI{30}{\minute} that is two to four times smaller than measured, because it has no slow polarisation at low current. The training data therefore understate the signature of a short in a cell at rest.

\begin{table}[t]
\centering\small
\caption{External-resistor tests on cell c4 (\SI{25}{\celsius}): voltage drop of the cell at rest at 50\% SOC against the two cell models, and the detector on the measured response, taken as the voltage of a 9p group with a short of one ninth of the resistance (20 noise realisations each). The resistors of 30 and \SI{100}{\ohm} were closed for \SI{2}{\hour}, the others for \SI{30}{\minute}.}
\label{tab:exp}
\setlength{\tabcolsep}{4.5pt}
\begin{tabular}{@{}lrrrrr@{}}
\toprule
Resistor across the cell (\si{\ohm}) & 100 & 30 & 10 & 3 & 1 \\
Current (\si{\ampere}) & 0.033 & 0.11 & 0.33 & 1.09 & 3.21 \\
\midrule
Drop after \SI{1}{\second}, measured (\si{\milli\volt}) & 0.2 & 1.1 & 3.8 & 14.6 & 40.6 \\
\quad MT-TDFN / cell of the twin & 0.2 / 0.2 & 0.8 / 0.7 & 2.3 / 2.0 & 7.8 / 6.6 & 23.0 / 19.6 \\
Drop after \SI{30}{\minute}, measured (\si{\milli\volt}) & 1.1 & 3.8 & 15.8 & 38.4 & 81.7 \\
\quad MT-TDFN / cell of the twin & 1.4 / 0.4 & 4.9 / 1.2 & 13.8 / 3.6 & 28.3 / 11.9 & 62.0 / 35.3 \\
Recovery \SI{1}{\hour} after opening, measured (\si{\milli\volt}) & -- & 3.1 & 11.5 & 34.5 & 77.4 \\
\quad MT-TDFN & -- & 5.7 & 11.8 & 26.8 & 58.1 \\
\midrule
Equivalent short in a 9p group (\si{\ohm}) & 11 & 3.3 & 1.1 & 0.33 & 0.11 \\
\multicolumn{6}{@{}l}{\textit{Cell at rest (parked module)}} \\
Found while the resistor was closed & 20 of 20 & 20 of 20 & 20 of 20 & 20 of 20 & 20 of 20 \\
Median delay (\si{\minute}) & 5.5 & 1.4 & 1.9 & 12.6 & 12.6 \\
Estimated resistance (\si{\ohm}) & 2.9 & 1.1 & 0.43 & 0.40 & 0.49 \\
Median delay with the cell of the twin (\si{\minute}) & 9.0$^{a}$ & 1.6 & 1.2 & 3.9 & 12.6 \\
\multicolumn{6}{@{}l}{\textit{Cell under the dynamic profile (module under load)}} \\
Found while the resistor was closed & -- & -- & 20 of 20 & 20 of 20 & -- \\
Median delay (\si{\minute}) & -- & -- & 1.1 & 3.6 & -- \\
Estimated resistance (\si{\ohm}) & -- & -- & 0.63 & 0.37 & -- \\
\bottomrule
\multicolumn{6}{@{}l}{\footnotesize $^{a}$ found in 6 of 20 realisations.}
\end{tabular}
\end{table}

\paragraph{Detector on the response at rest.} A cell loaded with a resistor $R$ carries the current that each cell of a 9p group carries when one of its cells has a short of $R/9$, if the cells share the current equally. The measured cell voltage is therefore the voltage of a 9p group with a short of \SIrange{0.11}{11}{\ohm}. It was given to the detector as one group of a parked module, with the other 22 groups at rest and all 23 voltages passed through the cell-monitor model of Section~\ref{sec:noise} (\SI{0.3}{\milli\volt} noise, \SI{0.1}{\milli\volt} resolution). In 20 noise realisations each, every short was found, in the right group, with no alarm before it closed and none in another group (Table~\ref{tab:exp}, Figs.~\ref{fig:exp}c,d and \ref{fig:exp2}b). The shorts of 1.1, 3.3 and \SI{11}{\ohm} were found after 1.9, 1.4 and \SI{5.5}{\minute}; the last one between 3.3 and \SI{7.7}{\minute} over the realisations. With the cell of the twin the \SI{11}{\ohm} short is found in 6 of 20 realisations only, and the test set, built on that cell, has no detection above \SI{10}{\ohm}. On a real cell the detection boundary of a parked module therefore appears to lie higher than the twin predicts; this rests on one cell at one state of charge. The two strongest shorts were found only after \SI{12.6}{\minute}: their signal exceeds the clipping range of the features, and \SI{0.11}{\ohm} is below the range of the training data. The estimated resistance did not follow the true value: it was 0.4 to \SI{0.5}{\ohm} for the three strongest shorts and three to four times too low at 3.3 and \SI{11}{\ohm}; the estimate is calibrated on the cell of the twin, whose response is smaller.

\paragraph{Detector on the response under load.} In the third test the cell follows a load profile while the resistor is closed. The equivalence holds under load: with a module current of nine times the cell current, the cell voltage is that of a 9p group with a short of $R/9$, here 0.33 and \SI{1.1}{\ohm}. The 22 other groups were given the voltage of the reference run, the shorted group the voltage of the run with the resistor, and the detector the module current. The two runs were made on different days and are not sampled together: within single seconds their currents differ by up to \SI{2.6}{\ampere}, because the current steps fall at slightly different instants. The voltage difference was corrected for this with one coefficient, fitted on the part before the resistor was closed (\SI{7.7}{\milli\ohm}). After the correction the two runs agree within \SI{0.2}{\milli\volt} rms before closing, which is also the repeatability of the cell and the fixture from one day to the next (Fig.~\ref{fig:exp2}c). Closing the resistor lowered the voltage by \SI{11.5}{\milli\volt} at \SI{3}{\ohm} and by \SI{3.6}{\milli\volt} at \SI{10}{\ohm}; the difference grew to 14 and \SI{4}{\milli\volt} after \SI{30}{\minute} and to 34 and \SI{10}{\milli\volt} at the end of the profile, at low state of charge.

With the detector armed five minutes into the profile, both shorts were found in all 20 noise realisations, \SI{1.1}{\minute} (\SI{1.1}{\ohm}) and \SI{3.6}{\minute} (\SI{0.33}{\ohm}) after closing, with no alarm before, none in another group, and none in a run without a short, where the highest probability was 0.68 (Fig.~\ref{fig:exp2}d). The estimated resistances were 0.63 and \SI{0.37}{\ohm}. Two remarks belong to this result. Without the correction for the current, the timing differences of the two runs appear as voltage spikes of up to \SI{20}{\milli\volt}, and the detector raised an alarm before the resistor was closed in all realisations: it relies on group voltages and a current that are sampled together. And with the detector armed at the start of the profile, where the two runs still differ by their rest at full charge (by 54 and \SI{3}{\milli\volt}), the shorts were found later, after 8.4 and \SI{5.6}{\minute}, without a false alarm.

\paragraph{What the tests do not cover.} All tests were made on one cell. The short is an external resistor: its heat stays outside the cell, and the nine cells of a group are assumed to share the current equally. The 22 healthy groups are at their rest level or are copies of one reference run, so the spread between real groups, which the observer has to remove, is absent, and the noise of the cell monitor is modelled. The thermal test with a heater under a foam cap (Fig.~\ref{fig:exploded}d) has not been run.

\subsection{Limitations}

The measurements of Section~\ref{sec:exp} cover the electrical signature of one cell, at rest and under one load profile, with the healthy groups and the cell monitor emulated; the thermal part of the model is not validated by measurement. The current-collection geometry (cases A and B) is not settled; the detection results pool both. The module twin uses an equivalent-circuit cell with assumed spreads and an estimated ribbon conductance; real packs add balancing currents, ageing spread and sensor drift. Scenarios are two hours long; longer windows with rest periods would extend the boundary towards higher resistances, as Eq.~(\ref{eq:floor}) suggests. The false-alarm rate was evaluated on these two-hour scenarios, and in the runs on the board the detector is re-armed after each short. In continuous operation over many hours without re-arming, the alarm probability of healthy groups rises; the effect sits in the state of the GRU, which was trained on two-hour sequences only. A periodic reset of this state or training on longer sequences is needed before continuous use and is left for future work. On the board, the cells are simulated: the runs validate the implementation, not the detection on real cells. Neighbouring cells are not heated by a short in the thermal model of the module, and escalation is not modelled. The detection statistics of the int8 detector were computed on a PC and have not been repeated on the board.

\subsection{Future work}
\label{sec:future}

The results point to the measurement, not the network, as the limit. The measured response of a cell at rest is larger than that of the equivalent-circuit cell used for training (Section~\ref{sec:exp}), so the next step on the model side is to train with the MT-TDFN cell or with measured responses, and to calibrate the resistance estimate on them. On the detector side, the false-alarm rate has to be established in continuous operation over many hours, and the network trained with quantisation in the loop. On the laboratory side, a resistor on one cell of a real parallel group, measured with a cell monitor, and the heater test of Fig.~\ref{fig:exploded}d are the tests that remain. Beyond that, three directions follow. First, cell-level impedance measurement: battery cell controllers with built-in electrochemical impedance spectroscopy, such as the NXP BMA7418 chipset \cite{NXP2025BMA}, can measure each cell or group at frequencies up to \SI{1}{\kilo\hertz}. Impedance-based temperature estimation is established \cite{Richardson2015,Beelen2016}, and a local temperature rise is the strongest signature of a soft short (Table~\ref{tab:missed}). A two-rate scheme, module-wide screening at \SI{1}{\hertz} with the detector of this paper followed by a cell-level impedance scan of the flagged group, will be studied in a separate paper. Second, longer observation windows (8--24~h with rest) for shorts above \SI{10}{\ohm}, and a second confirmation window to lower the false-alarm rate. Third, an internal hotspot of known power, for example a heater in the mandrel cavity, which would test the internal heat paths that an external heater cannot reach.

\FloatBarrier
\section{Conclusions}

A three-dimensional MT-TDFN model of the BYD FC4680 LFP cell that resolves the electrode sheet, the discrete tabs and the end hardware was used to describe soft internal shorts at any position. The electrical fingerprint of a soft short depends on its position relative to the tabs, while its leakage current hardly does; its internal peak is set by its footprint, while the can signal is not. Shorts inside the roll are not visible to the two NTCs of a 207-cell module, so detection must rely on the group voltages.

The detector references each group voltage to the module median, separates the load-dependent voltage from a slowly varying offset with a physics-based observer, and decides with one small two-rate GRU, trained on data from the cell model and a module twin. Using only the group voltages and the module current, it detects all permanent shorts below \SI{3}{\ohm} (median delay \SIrange{1.6}{4.8}{\minute}) and 61\% of those between 3 and \SI{10}{\ohm}, at 0.014 false alarms per module-hour in two-hour scenarios. Shorts below \SI{1}{\ohm} are still found with three times the measurement noise. In these simulated scenarios, above \SI{10}{\ohm} and for transient shorts shorter than about \SI{10}{\second}, the voltage signal of a 9p group is below the noise, although such shorts can heat a millimetre spot by tens of kelvin. These shorts remain undetected by group-voltage methods and can accumulate; cell-level impedance measurement is the most direct way to close this gap.

On an NXP S32K566 evaluation board, with the GRU executed on the neural processing unit, the detector takes \SI{0.48}{\milli\second} per second (\SI{1.14}{\milli\second} on the Cortex-M7 core alone) and \SI{206}{\kilo\byte} of RAM. With a simulated module it found 33 of 69 shorts of \SIrange{1}{10}{\ohm} in the right group in \SI{90}{\hour}, 19 of the 21 permanent shorts of \SIrange{1}{3}{\ohm} among them, without an alarm in a wrong group; with the GRU on the M7 it found 30. The false-alarm rate in continuous operation over many hours remains to be established.

In tests with external resistors of \SIrange{1}{100}{\ohm} on one cell, the measured voltage response at rest was two to four times larger than that of the equivalent-circuit cell used for training, while the MT-TDFN model without refit was within 30\% of it after \SI{30}{\minute}. Given the measured response, the detector found the equivalent group shorts of \SIrange{0.11}{11}{\ohm} at rest, and of 0.33 and \SI{1.1}{\ohm} under a dynamic load profile, in every noise realisation; under load, 1.1 and \SI{3.6}{\minute} after the short closed. The \SI{11}{\ohm} case lies above the boundary found on the simulated data, which were generated with the smaller response. The healthy groups and the cell monitor were emulated in these tests. A short in a real parallel group and the thermal part of the model remain to be tested.

\section*{CRediT authorship contribution statement}
\textbf{Remus Teodorescu:} Conceptualization, Methodology, Software, Formal analysis, Visualization, Writing -- original draft, Writing -- review and editing, Supervision, Funding acquisition.
\textbf{Nicolai A. Weinreich:} Investigation (laboratory tests), Data curation, Writing -- review and editing.
\textbf{Muhittin Berke Bilgin:} Investigation (tests on the evaluation board), Software, Writing -- review and editing.
\textbf{Wenzel Prochazka:} Resources (support on the S32K5 platform), Writing -- review and editing.
\textbf{Gergely Simon:} Resources (support on the S32K5 platform), Writing -- review and editing.

\section*{Declaration of competing interest}
W.~Prochazka is employed by NXP Semiconductors Austria GmbH \& Co KG and G.~Simon by NXP Laboratories UK Ltd; products of NXP are used in this work. The other authors declare that they have no known competing financial interests or personal relationships that could have appeared to influence the work reported in this paper.

\section*{Funding}
This work was supported by the Villum Foundation through the Villum Investigator project Smart Battery [grant number 222860]. The funder had no role in the study design, in the collection, analysis and interpretation of the data, in the writing of the article or in the decision to submit it.

\section*{Data availability}
The measured data of the resistor tests with their analysis and the MT-TDFN cell model are available at \url{https://github.com/RemusTeodorescu/4680-cell-models} (branch \emph{Micro-short-circuit-detection-in-LFP-4680-modules}) after the preprint of this paper is posted. The three-dimensional cell and module models, the detector and the firmware for the evaluation board are not public.

\section*{Declaration of generative AI and AI-assisted technologies in the manuscript preparation process}
During the preparation of this work the authors used Claude (Anthropic) to support the implementation of the model and analysis code, the preparation of the figures from the measured and simulated data, the literature search, and the drafting and editing of the text. No measured data were created or altered by the tool. After using this tool, the authors reviewed and edited the content as needed and take full responsibility for the content of the published article.

\end{document}